\documentclass[11pt]{article}
\usepackage[T1]{fontenc}
\usepackage[utf8]{inputenc}
\usepackage{lmodern}
\usepackage[margin=1in]{geometry}
\usepackage{amsmath,amssymb,amsthm,array,booktabs}
\usepackage{microtype}
\usepackage{xcolor}
\usepackage{xurl}
\usepackage[colorlinks=true,linkcolor=blue!45!black,citecolor=blue!45!black,urlcolor=blue!55!black]{hyperref}

\newtheorem{theorem}{Theorem}[section]
\newtheorem{lemma}[theorem]{Lemma}
\newtheorem{proposition}[theorem]{Proposition}
\newtheorem{corollary}[theorem]{Corollary}

\newcommand{\rt}{\operatorname{rt}}
\newcommand{\trdeg}{\operatorname{tr.deg}}
\newcommand{\one}{\mathbf{1}}
\newcommand{\R}{\mathbb{R}}
\newcommand{\Q}{\mathbb{Q}}
\newcommand{\symdiff}{\mathbin{\triangle}}

\title{An Asymptotic Bound of $0.111n^3$ for the\\Reset Thresholds of Synchronizing Automata}
\author{Qichao Wang\\[-1pt]
{\small Hebei University of Technology}
\and Daoyu Dong\\[-1pt]
{\small University of Electronic Science and Technology of China}}
\date{}

\hypersetup{
  pdftitle={An Asymptotic Bound of 0.111 n Cubed for the Reset Thresholds of Synchronizing Automata},
  pdfauthor={Qichao Wang and Daoyu Dong},
  pdfkeywords={synchronizing automata, Cerny conjecture, reset threshold, skew-symmetric matrices, kernel averaging, simultaneous mergers}
}

\begin{document}
\maketitle

\begin{abstract}
Let $R_n$ denote the largest reset threshold of a complete synchronizing automaton on $n$ states over an arbitrary finite alphabet. We prove that $\limsup_{n\to\infty}R_n/n^3<0.111$. We compare the lengths at which a positive proportion of pairs and of triples of states can be merged. A gap between these lengths allows us to reduce the rank of a word while retaining a prescribed state in its image. To estimate the decrease in rank, we average the degrees in a graph of mergeable pairs and count the fibres of a word of small rank. When words of subquadratic length reduce the rank by only a small fraction, we compare the minimum ranks attainable at lengths $\ell n^2$ and $2\ell n^2$. Five such comparisons suffice. The numerical part of the proof uses exact rational arithmetic.
\end{abstract}



\section{Introduction}

A word resets a deterministic automaton if it maps all the states to
one state. The length of a shortest such word is the \emph{reset
threshold}. Let $R_n$ be the largest reset threshold among complete
synchronizing automata with $n$ states, allowing any finite alphabet.
\v{C}ern\'y~\cite{cerny1964} constructed automata with reset threshold
$(n-1)^2$. The \v{C}ern\'y conjecture asserts that $R_n=(n-1)^2$.
Whether $R_n=o(n^3)$ is still open. For surveys see
Volkov~\cite{volkov2022} and Szyku\l a~\cite{szykula2026}.

The bound $R_n\le(n^3-n)/6$ of Pin and
Frankl~\cite{frankl1982,pin1983} stood for more than thirty years.
Szyku\l a~\cite{szykula2018} first reduced the leading coefficient
below $1/6$. Shitov~\cite{shitov2019} reduced it to
$7/48+15625/798768$, and Hong~\cite{hong2026} to $7/48$.
Gu~\cite{gu2026} obtained a coefficient strictly below $1/8$
by counting pairs in images of short words. We prove the following
bound.

\begin{theorem}\label{thm:main}
For complete synchronizing automata over arbitrary finite alphabets,
\[
                       \limsup_{n\to\infty}\frac{R_n}{n^3}
                            < \frac{111}{1000}.
\]
\end{theorem}

The rank of a word is the size of its image. Consider the cost of reducing the rank by one. Along a subsequence of strongly connected automata, let $m$ be the least limiting rank density attainable in $o(n^2)$ letters and let $A$ be a corresponding image. At rank $sn$, for $0<s<m/2$,
the cost in units of $n^2$ is at most $1/2-s$ in the limit.
Summing up to a third of the size of $A$ gives
\[
     \int_0^{m/3}(1/2-s)\,ds=\frac{m(3-m)}{18}\le\frac19.
\]
There is also the cost of reaching this rank. As $m$ tends to one,
the integral tends to $1/9$, which exceeds our bound by $1/9000$.

A random triple with uniform marginals on $A$ meets any subset of
$A$ of size greater than $|A|/3$ in more than one point on average.
The triples that can be merged by a given time have asymptotically
uniform marginals once they form a positive proportion of all
triples, at continuity points of the counting functions. This gives
a bound on the cost of a rank drop above density $m/3$
(Lemma~\ref{lem:tuple}). If pairs can be merged substantially earlier
than triples, we use the gap to shorten the first part of the reset
word. We can keep a specified point of its image while removing
almost all the points that merge quickly with it
(Proposition~\ref{prop:prune}).

We choose a point with as many such neighbours as possible. Let $V$ be a word of asymptotically
least rank among words of length $o(n^3)$. Any image in $A$ obtained
at this cost meets all but $o(n)$ of the fibres of $V$ on $A$,
since otherwise appending $V$ would reduce the limiting rank
further. Averaging over short words that map $A$ into itself
turns this observation into a lower bound on the number of points
we can remove (Corollary~\ref{cor:middle}).

When $m$ is close to one, the preceding estimates force the existence of a word
of length less than $0.00000902n^2$ and rank below $0.501n$
along a subsequence if the limiting reset ratio is at least $0.111$. We compare the minimum ranks
at lengths $\ell n^2$ and $2\ell n^2$. If the rank falls too little,
Hajnal's inequality for intersecting cliques gives a saving in the
integral above. Five applications force the rank below $0.329n$,
whereas the assumed reset threshold requires it to exceed $0.332n$.

\section{Preliminaries and asymptotic profiles}\label{sec:prelim}

Throughout, $\mathcal{A} = (Q, \Sigma, \delta)$ is a complete deterministic finite automaton with $n = |Q|$ states, acting on the right. We write $qw = \delta(q,w)$ for $q \in Q$ and $w \in \Sigma^*$, and $Sw = \{qw : q \in S\}$ for $S \subseteq Q$. All word lengths $|w|$ are measured in the original alphabet $\Sigma$.

For distinct $x, y \in Q$, let $\mu(x,y) = \min\{|w| : xw = yw\}$ be their \emph{merge time}. For $j \ge 0$, let $E_j$ be the simple graph on $Q$ whose edges are the unordered pairs $\{x,y\}$ with $\mu(x,y) \le j$, and let $G_j$ be the complementary graph on $Q$. For any $S \subseteq Q$ with $|S| \ge 2$, the \emph{compression time} of $S$ is
\[
  \tau(S) = \min\{|w| : |Sw| < |S|\}.
\]
Thus $\tau(S)>j$ precisely when $S$ is a clique of $G_j$. Define the \emph{maximum defect} within length $j$ by
\[
  D(j) = \max_{|w| \le j} (n - |Qw|),
\]
and for $0 \le i \le n-1$, let $\lambda_i = \min\{|w| : n - |Qw| \ge i\}$ be the minimum word length achieving defect at least $i$, so $\lambda_0 = 0$ and $\lambda_{n-1} = \rt(\mathcal{A})$.

\begin{lemma}[Reduction to strongly connected automata]\label{lem:scc}
Every complete synchronizing automaton $\mathcal{A}$ on $n$ states has a unique sink strongly connected component $Q_0 \subseteq Q$, which is itself a synchronizing automaton, and $\rt(\mathcal{A}) \le n(n-1) + \rt(\mathcal{A}|_{Q_0})$. In particular, if $\limsup_{n\to\infty} R_n/n^3 = \beta > 0$, then there exists a sequence of strongly connected synchronizing automata with $n \to \infty$ and $\rt(\mathcal{A}_n)/n^3 \to \beta$.
\end{lemma}

\begin{proof}
Since $\mathcal{A}$ is synchronizing, a reset state is reachable from every state, so there is a unique sink strongly connected component $Q_0$. Routing one state outside $Q_0$ into $Q_0$ at a time takes at most $n-1$ letters per state and at most $n(n-1)$ letters in total, after which a reset word for $\mathcal{A}|_{Q_0}$ synchronizes $Q$. Since $n(n-1) = o(n^3)$ and $\rt(\mathcal{A}|_{Q_0}) \le R_{|Q_0|}$, any sequence attaining $\beta > 0$ must have $|Q_0| \to \infty$ and $\rt(\mathcal{A}|_{Q_0})/|Q_0|^3 \to \beta$.
\end{proof}

We work with a sequence of strongly connected synchronizing automata $\mathcal{A}_n$ with $n \to \infty$. By diagonal selection, pass to a subsequence on which the limit
\[
  \tilde{d}(q)=\lim_{n\to\infty}D(\lfloor qn^2\rfloor)/n
\]
exists for every positive rational $q$. This defines a nondecreasing function on $\Q_{>0}$. For $t>0$, putting $d(t)=\sup_{q\in\Q_{>0},\,q<t}\tilde{d}(q)$ gives a bounded nondecreasing function on $(0,\infty)$ such that at every continuity point $t>0$ of $d$,
\[
  \lim_{n\to\infty} \frac{D(\lfloor tn^2\rfloor + r_n)}{n} = d(t)
\]
for every sequence $r_n = o(n^2)$. Set
\[
  c = d(0+) = \lim_{t\downarrow 0} d(t), \qquad m = 1 - c.
\]
Choosing continuity points tending to $0$ sufficiently slowly yields a sequence of words $v = v_n$ with $|v| = o(n^2)$ such that the \emph{stable image} $A = Qv$ satisfies
\[
  |A| = (m + o(1))n.
\]
By comparison with each positive continuity point of $d$, every word $w$ of length $o(n^2)$ satisfies $n - |Qw| \le (c + o(1))n$. In particular, for any word $u$ of length $o(n^2)$, the image $Au = Qvu$ satisfies $|A| - |Au| = o(n)$, and the \emph{return map} $g = uv$ maps $A$ into $A$ with $|A \setminus Ag| = o(n)$. We call $g = uv$ with $|u| \le n-1$ a \emph{short return}. Since $\mathcal{A}_n$ is strongly connected, for any $p, q \in A$ there exists a short return $g = uv$ ($|u| \le n-1$) such that $pg = q$. Route $p$ to a preimage of $q$ under $v$ in at most $n-1$ steps and append $v$.

The graph of pairs in $A$ that merge quickly will be used throughout. For $t > 0$, put
\[
  H_t = E_{\lfloor tn^2 \rfloor}[A].
\]
Passing to a further subsequence by diagonal selection on $\Q_{>0}$ as above, we obtain a nondecreasing function $f : (0,\infty) \to [0, m]$ such that at every continuity point $t > 0$ of $f$,
\[
  \lim_{n\to\infty} \frac{\Delta(H_t)}{n} = f(t).
\]
Here $\Delta(\cdot)$ denotes maximum degree.

\begin{lemma}[Uniform regularity and return invariance]\label{lem:reg-inv}
Let $t > 0$ be a continuity point of $f$, and write $H = H_t$ and $f = f(t)$, with $H(x,y) \in \{0,1\}$ denoting the adjacency indicator (zero on the diagonal). Then:
\begin{enumerate}
  \item[(i)] Every vertex $p \in A$ has degree $(f + o(1))n$ in $H$, uniformly in $p \in A$.
  \item[(ii)] Uniformly over maps $g$ induced by words with $Ag\subseteq A$ and $|g|\le L_n$ for any fixed budget $L_n=o(n^2)$,
  \begin{equation}\label{eq:M1}
    \max_{p \in A} \sum_{q \in A} |H(p,q) - H(pg, qg)| = o(n).
  \end{equation}
\end{enumerate}
\end{lemma}

\begin{proof}
For (i), we use the degree transport argument of Hong~\cite{hongtransport}. Let $z \in A$ attain the maximum degree at the earlier time $j' = \lfloor tn^2 \rfloor - (n-1 + |v|)$. Given any $p \in A$, choose a short return $g = uv$ ($|u| \le n-1$) with $pg = z$. Since $|A \setminus Ag| = o(n)$, all but $o(n)$ neighbours of $z$ in $E_{j'}[A]$ lie in $Ag$. Picking one preimage in $A$ under $g$ for each such neighbour produces distinct vertices in $A$ that merge with $p$ within $|g| + j' \le \lfloor tn^2 \rfloor$ steps. By continuity of $f$ at $t$, $\Delta(E_{j'}[A]) = (f + o(1))n$, proving (i).

For (ii), let $g$ be such a word, so $|g|=o(n^2)$ and $|A \setminus Ag| = o(n)$, whence $g$ also has at most $o(n)$ collisions on $A$. Put $j'' = \lfloor tn^2 \rfloor - |g|$. For any $p \in A$, part (i) and continuity at $t$ give that $pg$ has $(f + o(1))n$ neighbours in $E_{j''}[A]$, of which $(f - o(1))n$ lie in $Ag$. Each preimage $q \in A$ of such a neighbour satisfies both $H(pg, qg) = 1$ and $H(p,q) = 1$. Since $|\{q \in A : H(p,q) = 1\}| = (f + o(1))n$ and $|\{q \in A : H(pg, qg) = 1\}| \le \deg_H(pg) + (|A| - |Ag|) = (f + o(1))n$, the two sets of $q \in A$ overlap in $(f - o(1))n$ elements, giving~\eqref{eq:M1}.
\end{proof}

The time spent at each rank gives a step function whose integral is the normalized reset threshold.

\begin{lemma}[Gap integration]\label{lem:gap-int}
Let $\Delta_i = \lambda_{i+1} - \lambda_i$ for $0 \le i \le n-2$. If $\Delta_i > 0$, then every word $w$ of length $\lambda_i$ with $n - |Qw| \ge i$ satisfies $|Qw| = n - i$ and $\Delta_i \le \tau(Qw)$. Moreover, if $C_n = n - |A|$ and $\psi : (0, m) \to [0, 1/2]$ is a measurable function such that
\[
  \limsup_{n\to\infty} \max_{|S| = \lceil sn \rceil} \frac{\tau(S)}{n^2} \le \psi(s)
\]
for almost every $s \in (0, m)$, then $\limsup_{n\to\infty} (\rt(\mathcal{A}_n) - \lambda_{C_n})/n^3 \le \int_0^m \psi(s)\,ds$.
\end{lemma}

\begin{proof}
If $\Delta_i > 0$, no word of length $\lambda_i$ has defect $\ge i+1$, so every minimizer $w$ at $i$ has $|Qw| = n - i$. Appending a shortest word compressing $Qw$ gives defect $\ge i+1$, so $\Delta_i \le \tau(Qw)$. Define a step function $\varphi_n$ on $(0, 1]$ by setting $\varphi_n(s) = \Delta_i/n^2$ on $((n-i-1)/n, (n-i)/n]$ for $C_n \le i \le n-2$ and $\varphi_n(s) = 0$ elsewhere. Since every pair merges in at most $\binom{n}{2}$ steps, $0 \le \varphi_n(s) \le 1/2$. Furthermore, $\int_0^1 \varphi_n(s)\,ds = (\rt(\mathcal{A}_n) - \lambda_{C_n})/n^3$. For every $s \in (0, m)$, eventually $s < |A|/n = 1 - C_n/n$, so $\varphi_n(s) \le \max_{|S|=\lceil sn\rceil} \tau(S)/n^2$. Bounded reverse Fatou's lemma yields the integral bound.
\end{proof}

We say that a map $g:A\to A$ permutes the blocks of a partition
$\{B_1,\ldots,B_r\}$ if $B_i g\subseteq B_{\pi(i)}$ for some
permutation $\pi$ of the indices.

\begin{lemma}[Invariant partitions]\label{lem:no-partition}
In a strongly connected synchronizing automaton, let $A = Qv$ be any image of a word $v$. There is no partition of $A$ into $r \ge 2$ nonempty blocks that is permuted by every short return $uv$ with $|u| \le n-1$.
\end{lemma}

\begin{proof}
Suppose $A = B_1 \sqcup \dots \sqcup B_r$ ($r \ge 2$) is permuted by every short return $uv$ ($|u| \le n-1$). Choose one representative $x_j \in B_j$ for each $j$, put $X = \{x_1, \dots, x_r\}$, and let $W = v^{-1}(B_1) \subseteq Q$. For every word $u$ with $|u| \le n-1$, the return $uv$ permutes the blocks, so the states $x_1 uv, \dots, x_r uv$ lie in distinct blocks. Hence exactly one element of $X$ maps into $W$ under $u$.

Consider the indicator row vector $\one_X \in \R^Q$ and the pushforward subspaces $V_j = \operatorname{span}\{\one_X u : |u| \le j\}$ for $j \ge 0$, where $(\one_X u)_q = |\{x \in X : xu = q\}|$. Since $\dim V_0 = 1$ and $V_j = V_{j+1}$ implies $V_j$ is invariant under all letters, the ascending chain stabilizes by $j = n-1$. Every generator of $V_{n-1}$ satisfies $(\one_X u)(\one_W - \frac{1}{r}\one_Q) = 1 - \frac{r}{r} = 0$, so this orthogonality holds for \emph{all} words $u \in \Sigma^*$. Applying a reset word $u$ maps all $r$ elements of $X$ to one state, yielding $(\one_X u)\one_W \in \{0, r\}$, which contradicts $(\one_X u)\one_W = 1$ since $r \ge 2$.
\end{proof}

\paragraph{The subcubic rank.}
Extract limits of the minimum rank divided by $n$ within
$\lfloor n^3/i\rfloor$ letters for every positive integer $i$.
Let $\alpha$ be their supremum. Comparison with each fixed $i$
shows that every sequence of words of length $o(n^3)$ has lower
limiting rank density at least $\alpha$. Taking $i\to\infty$
sufficiently slowly gives words $V$ of length $o(n^3)$ with
$|QV|/n\to\alpha$. In particular $\alpha\le m$.
In Lemma~\ref{lem:gap-int} we may replace $A$ by $QV$ and $m$ by
$\alpha$, since $\lambda_{n-|QV|}\le |V|=o(n^3)$.
Thus we integrate only over $(0,\alpha)$. If $\alpha=0$, the pair
bound gives reset time $o(n^3)$. Henceforth assume $\alpha>0$.

\section{Skew-symmetric recovery and short-image compression profiles}\label{sec:skew}

Suppose that a graph on an image of a short word records the
pairs which merge within a given time. We want to bound the number
of such pairs that occur in images of words of any length. Gu's
linear forms~\cite{gu2026} give one relation for each of these pairs
once the forms on the complementary graph span all the forms on
the short image. We first give a sufficient condition for this
spanning property.

\subsection{Recovering missing pairs via skew-symmetric matrices}

Let $M \ge 2$ and $1 \le d < M$ be integers, and put $r = M - d$. Given vectors $z_1, \dots, z_M \in \R^d$, define the $\binom{M}{2}$ linear forms on $(\R^d)^M$:
\[
  L_{ij}(v) = z_i^\top v_j - z_j^\top v_i \qquad (1 \le i < j \le M), \quad v = (v_1, \dots, v_M) \in (\R^d)^M.
\]
For $r \ge 1$ and $l \ge 1$, define
\[
  C_r(l) = \begin{cases}
    lr - \binom{l+1}{2}, & l < r,\\[2pt]
    \binom{r}{2}, & l \ge r.
  \end{cases}
\]

\begin{lemma}[Skew-symmetric recovery]\label{lem:skew-recovery}
Suppose the entries of $z_1, \dots, z_M \in \R^d$ are algebraically independent over $\Q$. Let $B$ be a simple graph on $\{1, \dots, M\}$ with $e = |E(B)|$ edges and maximum degree $b = \Delta(B)$. If
\begin{equation}\label{eq:S1}
  \min(e, 2lb) \le C_r(l) \qquad \text{for every } 1 \le l \le \lfloor M/2 \rfloor,
\end{equation}
then the forms $\{L_{ij} : \{i,j\} \notin E(B)\}$ span all $\binom{M}{2}$ forms $L_{ij}$.
\end{lemma}

\begin{proof}
Form the $M \times d$ matrix $Z$ with rows $z_1^\top, \dots, z_M^\top$. A linear relation $\sum_{i<j} a_{ij} L_{ij} = 0$ corresponds to the $M \times M$ skew-symmetric matrix $A = (a_{ij})$ satisfying $AZ = 0$. If $P \in \R^{r \times M}$ is a matrix whose rows form a basis of $\ker Z^\top$, then $AZ = 0$ if and only if $A = P^\top D P$ for a skew-symmetric $D \in \R^{r \times r}$. Thus the space of linear relations has dimension $\binom{r}{2}$, and the forms outside $B$ span all forms if and only if the projection of $\{P^\top D P : D^\top = -D\}$ onto the coordinate set $E(B)$ is surjective. By Frobenius duality ($\operatorname{tr}(W^\top P^\top D P) = -\operatorname{tr}(PWP^\top D)$), surjectivity fails if and only if there exists a nonzero skew-symmetric matrix $W$ supported on $E(B)$ such that $PWP^\top = 0$.

First suppose $P \in \R^{r \times M}$ has entries algebraically independent over $\Q$, so $\trdeg_\Q \Q(P) = rM$. Suppose for contradiction that a nonzero skew-symmetric $W$ supported on $E(B)$ satisfies $PWP^\top = 0$, and let $\operatorname{rank}(W) = 2l$ ($1 \le l \le \lfloor M/2 \rfloor$). By successive elimination of a nonzero off-diagonal entry and its skew-symmetric Schur complement, $W$ possesses a nonsingular $2l \times 2l$ principal submatrix $W_{II}$. Since $\operatorname{rank}(W) = 2l$, the Schur complement $W_{I^c I^c} - W_{I^c I} W_{II}^{-1} W_{I I^c}$ vanishes, so $W$ is rationally determined by the entries in the $2l$ rows indexed by $I$. Those rows meet at most $\min(e, 2lb)$ edges of $B$. Scaling one nonzero entry of $W_{II}$ to $1$ therefore gives
\[
  \trdeg_\Q \Q(W) \le \min(e, 2lb) - 1.
\]

Let $K = \Q(W)$. Over $K$, the alternating bilinear form defined by $W$ decomposes $K^M = V_1 \oplus V_0$, where $V_0 = \ker W$ has dimension $M - 2l$ and $W|_{V_1}$ is nondegenerate of dimension $2l$. Passing to a $K$-basis adapted to this splitting leaves $\trdeg_K K(P)$ unchanged and splits $P$ into blocks $P_1 \in \R^{r \times 2l}$ and $P_0 \in \R^{r \times (M-2l)}$. The condition $PWP^\top = 0$ states that the row space of $P_1$ is totally isotropic in $V_1$. Hence $j := \operatorname{rank}(P_1) \le \min(r, l)$.

Choose $j$ linearly independent rows of $P_1$. The $t$-th such row ($1 \le t \le j$) is orthogonal under the nondegenerate alternating form $W|_{V_1}$ to the preceding $t-1$ rows, imposing $t-1$ independent linear equations over the field generated by $K$ and the earlier rows. Thus these $j$ rows contribute at most $\sum_{t=1}^j (2l - (t-1)) = 2lj - \binom{j}{2}$ to $\trdeg_K K(P)$. Each of the remaining $r - j$ rows of $P_1$ is a linear combination of the first $j$ rows, contributing at most $j(r - j)$, while $P_0$ contributes at most $r(M - 2l)$. Summing gives
\[
  \trdeg_K K(P) \le rM - \Bigl((r - j)(2l - j) + \binom{j}{2}\Bigr).
\]
For $0 \le j < \min(r,l)$, replacing $j$ by $j+1$ changes $(r-j)(2l-j) + \binom{j}{2}$ by $(j - r) + (2j - 2l) + 1 \le -2$, so the deficit is minimized at $j = \min(r,l)$, where it equals $C_r(l)$. Combining with~\eqref{eq:S1} gives
\[
  \trdeg_\Q \Q(P) \le \trdeg_\Q \Q(W) + \trdeg_K K(P) \le \min(e, 2lb) - 1 + rM - C_r(l) \le rM - 1,
\]
a contradiction.

Hence no such $W$ exists for generic $P$. Choosing a full-column-rank $Z_0 \in \R^{M \times d}$ whose columns form a basis of $\ker P$ shows that at $Z_0$ the forms outside $B$ have rank $\binom{M}{2} - \binom{r}{2}$. Thus some $\bigl(\binom{M}{2} - \binom{r}{2}\bigr) \times \bigl(\binom{M}{2} - \binom{r}{2}\bigr)$ minor of these forms is a nonzero polynomial in the entries of $Z$, and therefore remains nonzero whenever the entries of $Z$ are algebraically independent over $\Q$.
\end{proof}

To apply Lemma~\ref{lem:skew-recovery} asymptotically, define for $b_0 > 0$ and $0 \le h \le b_0$,
\begin{equation}\label{eq:S2}
  q(b_0, h) = \begin{cases}
    \sqrt{b_0 h}, & h \le b_0 / 16,\\[2pt]
    2h + b_0 / 8, & h \ge b_0 / 16.
  \end{cases}
\end{equation}

\begin{corollary}\label{cor:q-threshold}
Fix $b_0 > 0$, $0 \le h \le b_0$, and $\rho \in (q(b_0, h), b_0)$. For any sequence of graphs $B$ on $M = (b_0 + o(1))n$ vertices with $\Delta(B) \le (h + o(1))n$, condition~\eqref{eq:S1} holds for every integer sequence $r=(\rho+o(1))n$ and all sufficiently large $n$.
\end{corollary}

\begin{proof}
We have $e \le Mb/2$ where $b = \Delta(B)$. Note that $q(b_0, h) \ge \sqrt{b_0 h}$ always (by AM--GM, $2h + b_0/8 \ge \sqrt{b_0 h}$). For $l \ge r$, \eqref{eq:S1} follows from $Mb \le r(r-1)$, which holds eventually since $\rho > \sqrt{b_0 h}$. For $1 \le l < r$, dividing~\eqref{eq:S1} by $l$ reduces it to $\min(Mb/(2l), 2b) + (l+1)/2 \le r$.
If $r \le M/4$, then $l < r$ implies $2b + (l+1)/2 \le 2b + r/2$, so $r \ge 4b + 1$ suffices. Since $r \le M/4$ forces $\rho \le b_0/4$ and hence $h \le b_0/16$, we have $\rho > \sqrt{b_0 h} \ge 4h$, so $r \ge 4b + 1$ eventually.
If $r > M/4$, then for $l \le M/4$ we require $2b + M/8 + 1/2 \le r$, which holds eventually because $2h + b_0/8 \le b_0/4 \le \rho$ when $h \le b_0/16$, and $2h + b_0/8 = q(b_0,h) < \rho$ when $h \ge b_0/16$. For $M/4 \le l < r$, the function $Mb/(2l) + (l+1)/2$ is convex in $l$, so it is bounded by its values at $l = M/4$ and $l = r$, both already verified.
\end{proof}

\subsection{A finite-time closure bound}

We use Gu's closure construction~\cite{gu2026} with two degree
thresholds. The larger one allows us to pass to the next letter,
and the smaller one suffices for the linear equations.

\begin{theorem}[Finite-time closure bound]\label{thm:closure}
Consider a sequence of automata on $n \to \infty$ states. Let $L=L_n$ be an integer with $L/n\to\infty$, and let $A \subseteq Q$ have size $(b_0 + o(1))n$ with $b_0 > 0$. Let $t = t_n \ge 0$ and $0 \le h \le b_0$ be such that every short image $Y = Au$ with $|u| \le L$ satisfies
\begin{equation}\label{eq:S3}
  |Y| = |A| - o(n), \qquad \Delta(E_{t+L}[Y]) \le (h + o(1))n,
\end{equation}
uniformly in $u$. Put $q = q(b_0, h)$ and assume $q < b_0$. Then the number of edges of $E_t$ lying in at least one image $Aw$ (over words $w \in \Sigma^*$ of arbitrary length) is at most
\begin{equation}\label{eq:S4}
  \left(\frac{(1 - b_0 + q)^2}{2} + o(1)\right)n^2.
\end{equation}
\end{theorem}

\begin{proof}
Fix $\epsilon > 0$ with $q + 4\epsilon < b_0$, and set
\[
  d = \lfloor (b_0 - q - 4\epsilon)n \rfloor, \qquad D = \lfloor (b_0 - q - 2\epsilon)n \rfloor.
\]
Choose vectors $z_x \in \R^d$ ($x \in Q$) with algebraically independent entries over $\Q$. Since $q \ge h$, every short image $Y = Au$ ($|u| \le L$) has minimum degree at least $D + \epsilon n$ in $G_{t+L}[Y]$ for large $n$. By Lemma~\ref{lem:skew-recovery} and Corollary~\ref{cor:q-threshold} (applied with $\rho = q + 4\epsilon$, noting that $M - d = (q + 4\epsilon + o(1))n$), on every short image $Y$ the forms $\{L_{xy} : \{x,y\} \in E(G_{t+L}[Y])\}$ span all pairwise forms on $Y$.

For each stage $0 \le i \le L$ and subset $X \subseteq Q$, define the closure $C_i(X)$ as the smallest superset of $X$ closed under the following rule: add $y \in Q$ whenever there exists a word $u$ with $|u| \le i$ such that
\[
  \bigl|\{p \in A : pu \in C_i(X) \cap N_{G_{t+L-i}}(y)\}\bigr| \ge D.
\]
This closure operator is monotone in both $X$ and $i$. Moreover, whenever $y$ is added via $u$, since $|A| - |Au| = o(n)$ by~\eqref{eq:S3}, the witnessing inputs map to at least $D - o(n) \ge d$ distinct earlier vertices in $C_i(X) \cap N_{G_t}(y)$. For every letter $a \in \Sigma$ and $0 \le i < L$, we have
\[
  C_i(X)a \subseteq C_{i+1}(Xa),
\]
because $\{pu, y\} \in E(G_{t+L-i})$ implies $\{pua, ya\} \in E(G_{t+L-(i+1)})$, so the same inputs $p \in A$ witness $ya$ via $ua$.

Next, let $B$ be the $n \times n$ adjacency matrix of $G_{t+L}$. Since $\|B\|_F^2 \le n^2$, truncating the spectral decomposition of $B$ to eigenvalues of modulus at least $\xi n$, where $\xi = \epsilon^2/64$, leaves a matrix $B_{\mathrm{top}}$ of rank at most $\xi^{-2}$ and remainder $B_{\mathrm{rem}} = B - B_{\mathrm{top}}$ with $\|B_{\mathrm{rem}}\|_2 \le \xi n$. Every indicator vector $\one_X$ has $\|B_{\mathrm{top}}\one_X\|_2 \le \|B\one_X\|_2 \le n^{3/2}$, so the ball of radius $n^{3/2}$ in the image of $B_{\mathrm{top}}$ can be covered by $K(\epsilon)$ balls of radius $\xi n^{3/2}$, where $K(\epsilon)$ depends only on $\epsilon$. This partitions all short images into at most $K(\epsilon)$ classes such that any two images $X, Y$ in the same class satisfy
\[
  \|B(\one_X - \one_Y)\|_2 \le 2\xi n^{3/2} + \xi n \sqrt{2n} \le 4\xi n^{3/2},
\]
and hence by Cauchy--Schwarz, $\|B(\one_X - \one_Y)\|_1 \le 4\xi n^2 = \epsilon^2 n^2 / 16$.

If $X = Au_1$ and $Y = Au_2$ lie in the same class with $|u_1|, |u_2| \le i$, then at most $\epsilon n/8$ vertices $y \in Y$ can satisfy $|N_{G_{t+L}}(y) \cap X| < |N_{G_{t+L}}(y) \cap Y| - \epsilon n/2$. Since every $y \in Y$ has at least $D + \epsilon n$ neighbours in $Y$, all but at most $\epsilon n/8$ vertices of $Y$ have at least $D + \epsilon n/2$ neighbours in $X$ (and thus at least $D$ inputs $p \in A$ mapping into $X \cap N_{G_{t+L-i}}(y)$ under $u_1$), so they enter $C_i(X)$. Each remaining vertex of $Y$ then has at least $D + \epsilon n - \epsilon n/8 > D$ neighbours among those already in $C_i(X)$ and enters $C_i(X)$ via $u_2$. Hence $Y \subseteq C_i(X)$, and by symmetry $C_i(X) = C_i(Y)$.

For each class $\alpha \in \{1, \dots, K(\epsilon)\}$, pick one earliest short image $X_\alpha$ in that class (if any) and set $\mathcal{C}_i(\alpha) = C_i(X_\alpha)$ once $i$ reaches the length of $X_\alpha$ (and $\varnothing$ earlier). As $i$ runs from $0$ to $L$, each of the $K(\epsilon)$ nested chains $\mathcal{C}_i(\alpha)$ can grow at most $n$ times. Since $L/n \to \infty$, for large $n$ there exists $i < L$ such that $\mathcal{C}_i(\alpha) = \mathcal{C}_{i+1}(\alpha)$ for all $\alpha$. Let $\mathcal{F}$ be the collection of nonempty sets $\mathcal{C}_i(\alpha)$ at this stage. Then $A \subseteq \mathcal{C}_i(\alpha_0)$ for the class $\alpha_0$ of $A$, and for each $\mathcal{C}_i(\alpha) = C_i(X_\alpha) \in \mathcal{F}$ and letter $a \in \Sigma$, $X_\alpha a$ has length at most $i+1$, so it lies in some class $\beta$ with $C_{i+1}(X_\alpha a) = \mathcal{C}_{i+1}(\beta) = \mathcal{C}_i(\beta) \in \mathcal{F}$. By the shift inclusion, $\mathcal{C}_i(\alpha)a \subseteq \mathcal{C}_i(\beta)$. Inductively, every image $Aw$ ($w \in \Sigma^*$) is contained in some member of $\mathcal{F}$.

Finally, let $v \in (\R^d)^Q$ be annihilated by all forms $L_{xy}$ with $\{x,y\} \in E(G_t)$. On any subset $S$ of at least $d$ points where all pairwise forms vanish, the values $v_p$ on a $d$-element basis determine a unique matrix $M$ with $v_p = M z_p$. The pairwise equations among basis elements force $M^\top = M$, and the equations against the basis force $v_q = M z_q$ for all $q \in S$. By the same argument, if $v_p = M z_p$ on $S$ and $y$ has at least $d$ neighbours in $S$ in $G_t$, then $v_y = M z_y$ as well. Applying this to each starting image $X_\alpha$ (where Lemma~\ref{lem:skew-recovery} gives all pairwise forms) and inductively along the closure rule shows that every pair $\{x,y\}$ lying in any member of $\mathcal{F}$ has $L_{xy}(v) = 0$. Therefore every pair $\{x,y\} \in E(E_t)$ appearing in some $Aw$ lies in $\operatorname{span}\{L_{pq} : \{p,q\} \in E(G_t)\}$, yielding one linearly independent relation per edge (since each such edge contributes its own coordinate outside $G_t$). As the space of all linear relations among the $\binom{n}{2}$ forms has dimension $\binom{n-d}{2}$, the number of such edges is at most $\binom{n-d}{2}$. Dividing by $n^2$ and letting $\epsilon \downarrow 0$ yields~\eqref{eq:S4}.
\end{proof}

\section{A quantitative mixing inequality on a stable image}\label{sec:mixing}

Fix a positive continuity point $t$ of the degree profile $f$ with $f = f(t) > 0$, and write $H = H_t = E_{\lfloor tn^2\rfloor}[A]$. For $U, V \subseteq A$, let
\[
  e(U, V) = \sum_{x \in U,\, y \in V} H(x, y)
\]
count ordered incidences in $H$ (counting internal edges in both orders).

In the Kemperman inequality for compact groups, connectedness
rules out proper open subgroups~\cite{kemperman1964,tao2011}.
Here Lemma~\ref{lem:no-partition} rules out a partition preserved
by the short returns.

\begin{theorem}[Two-set mixing inequality]\label{thm:mixing}
Let $U, V \subseteq A$ satisfy $|U|/n \to x$ and $|V|/n \to y$. Then for every $p$ with $0 \le p \le \min(x, y, f)$,
\begin{equation}\label{eq:M2}
  \liminf_{n\to\infty}\frac{e(U, V)}{n^2} \ge p(x + y + f - m - p).
\end{equation}
\end{theorem}

\begin{proof}
For $p=0$ the right side is zero. The case $p=f$ follows by continuity, so fix $0<p<f$. Consider the functional
\[
  J(U, V) = p\frac{|U| + |V|}{n} - \frac{e(U, V)}{n^2}.
\]
The set of attainable limiting triples $\bigl(\lim |U|/n,\, \lim |V|/n,\, \lim e(U,V)/n^2\bigr)$ over all further subsequences and pairs $U, V \subseteq A$ with limiting sizes $x, y \ge p$ is compact in $[p, m]^2 \times [0, m^2]$ by diagonal selection. Let $M^*$ be the maximum of $p(x+y) - \zeta$ over all attainable triples $(x, y, \zeta)$. Suppose for contradiction that
\[
  M^* > p(m - f + p).
\]
Among all attainable triples achieving $M^*$, choose one minimizing $x$ first, and then minimizing $y$. By symmetry of $H$, $J(U,V) = J(V,U)$, so $x \le y$. Moreover, $p < x \le y < m$:
\begin{itemize}
  \item If $x = p$, then by Lemma~\ref{lem:reg-inv}(i) every $u \in U$ has at least $(f + y - m - o(1))n$ neighbours in $V$, giving $e(U,V)/n^2 \ge p(f + y - m) - o(1)$ and hence $M^* \le p(m - f + p)$.
  \item If $y = m$, then $e(U,V)/n^2 = fx + o(1)$, so $M^* = p(x + m) - fx = pm - (f - p)x \le p(m - f + p)$ since $x \ge p$ and $f > p$.
\end{itemize}
Fix a subsequence and a sequence of pairs $(U, V)$ attaining this extremal triple $(x, y, \zeta)$.

\medskip\noindent\emph{Degrees in an extremal pair.}
For $W \subseteq A$ and $z \in A$, put $d_W(z) = \frac{1}{n}\sum_{w \in W} H(z, w)$. For every fixed $\epsilon > 0$,
\[
  \bigl|\{z \in A \setminus U : d_V(z) < p - \epsilon\}\bigr| = o(n),
\]
since adding this set to $U$ would increase $J$ by at least $\epsilon |\{z \in A \setminus U : d_V(z) < p - \epsilon\}|/n$. Furthermore,
\begin{equation}\label{eq:M3}
  \lim_{\epsilon \downarrow 0} \limsup_{n\to\infty} \frac{1}{n}\bigl|\{z \in U : d_V(z) \ge p - \epsilon\}\bigr| = 0.
\end{equation}
Otherwise there would exist $\delta > 0$ and a subsequence along which $\epsilon \to 0$ and $|\{z \in U : d_V(z) \ge p - \epsilon\}| \ge \delta n$. Removing $\lfloor \min(\delta, (x-p)/2)n \rfloor$ such vertices from $U$ would preserve the size constraint $\ge p$ and the maximum $M^*$ while strictly lowering $x$, contradicting minimality. The symmetric statements hold for $V$ and $d_U$, using the minimality of $y$.

By Lemma~\ref{lem:reg-inv}(ii), for any bounded product $g$ of short returns we have $d_{Wg}(zg) = d_W(z) + o(1)$ uniformly in $z \in A$ and $|A \setminus Ag| = o(n)$. Hence every such translate $(Ug, Vg)$ attains the same extremal triple $(x, y, \zeta)$ and satisfies the same threshold estimates.

\medskip\noindent\emph{Intersections of translates.}
For any two pairs $(U_1, V_1)$ and $(U_2, V_2)$ in $A$, checking each ordered pair $(u, v) \in A^2$ shows
\[
  e(U_1 \cap U_2, V_1 \cup V_2) + e(U_1 \cup U_2, V_1 \cap V_2) \le e(U_1, V_1) + e(U_2, V_2),
\]
and therefore
\[
  J(U_1 \cap U_2, V_1 \cup V_2) + J(U_1 \cup U_2, V_1 \cap V_2) \ge J(U_1, V_1) + J(U_2, V_2).
\]
Let $(U_1, V_1)$ and $(U_2, V_2)$ be two bounded-factor translates along a subsequence on which their intersection densities converge. If both $|U_1 \cap U_2|/n$ and $|V_1 \cap V_2|/n$ have limits at least $p$, then both pairs on the left are admissible and hence achieve $M^*$. Minimality of $x$ forces $|U_1 \cap U_2|/n \to x$, so $|U_1 \symdiff U_2| = o(n)$ and $|U_1 \cup U_2|/n \to x$. Minimality of $y$ on $(U_1 \cup U_2, V_1 \cap V_2)$ then forces $|V_1 \cap V_2|/n \to y$, so $|V_1 \symdiff V_2| = o(n)$. Otherwise, at least one intersection density is strictly below $p$, whence
\[
  \max\bigl(|U_1 \symdiff U_2|,\, |V_1 \symdiff V_2|\bigr) \ge \bigl(2(x - p) - o(1)\bigr)n.
\]

\medskip\noindent\emph{Bounding the number of translates.}
Suppose $(U_1, V_1)$ and $(U_2, V_2)$ are separated as above, say $|U_1 \setminus U_2| \ge (x - p - o(1))n$ (the other cases are symmetric). By~\eqref{eq:M3}, choose $\epsilon > 0$ small enough that $|\{z \in U_1 : d_{V_1}(z) \ge p - 2\epsilon\}| \le \frac{x-p}{4}n$ for large $n$. Outside $U_2$, only $o(n)$ points have $d_{V_2}(z) < p - \epsilon$. Thus on at least $\frac{x-p}{2}n$ points $z \in U_1 \setminus U_2$, we have $d_{V_2}(z) - d_{V_1}(z) \ge \epsilon$, giving
\[
  \|H(\one_{V_1} - \one_{V_2})\|_1 \ge \frac{\epsilon(x - p)}{2}\,n^2.
\]
Apply the spectral truncation in the proof of Theorem~\ref{thm:closure}
to $H$ with $4\xi<\epsilon(x-p)/2$. Partition the indicators of
the $U_i$ and of the $V_i$ by the resulting cover. Two separated
translates cannot lie in the same pair of classes. Hence there are
at most $K_0$ mutually separated translates, where $K_0$ depends only on $x,p,\epsilon$.

\medskip\noindent\emph{An invariant partition.}
Maximizing over all further subsequences, select a finite family $\{(U_i, V_i)\}_{i=1}^L$ ($1 \le L \le K_0$) of pairwise separated bounded-factor translates of $(U, V)$ with $L$ as large as possible, including $(U_1, V_1) = (U, V)$.

Every short return $g$ must permute this family up to $o(n)$ symmetric difference, uniformly in $g$. Otherwise there would exist a sequence of short returns $g_n$ and an index $i$ such that $(U_i g_n, V_i g_n)$ stays separated from all $(U_j, V_j)$ along a subsequence (after passing to convergent intersection densities), contradicting the maximality of $L$. Moreover distinct members remain distinct because $g$ loses $o(n)$ points. Let $\pi_g \in S_L$ denote the induced permutation.

For each $z \in A$, form the vector $D(z) = (d_{V_1}(z), \dots, d_{V_L}(z)) \in [0, 1]^L$. By Lemma~\ref{lem:reg-inv}(ii) and the $o(n)$ agreement $V_i g \approx V_{\pi_g(i)}$, we have
\[
  d_{V_{\pi_g(i)}}(zg) = d_{V_i}(z) + o(1) \qquad (1 \le i \le L),
\]
uniformly over $z \in A$ and all short returns $g$. In particular, the sorted vector $\operatorname{sort}(D(z))$ changes by $o(1)$ under every short return. Since any $z \in A$ can be mapped to any $z' \in A$ by a short return, all sorted vectors $\operatorname{sort}(D(z))$ agree up to $o(1)$. Passing to a further subsequence so that one sorted vector converges to a fixed list $\Lambda = (\lambda_1, \dots, \lambda_L)$, every coordinate of every $D(z)$ lies within $o(1)$ of the finite set $\{\lambda_1, \dots, \lambda_L\}$.

For sufficiently large $n$, let $\widetilde{D}(z)$ be obtained by rounding each coordinate of $D(z)$ to the nearest distinct value in $\{\lambda_1, \dots, \lambda_L\}$. Then for every short return $g$ and every $z \in A$, $\widetilde{D}(zg)$ is obtained from $\widetilde{D}(z)$ by permuting its coordinates according to $\pi_g$ \emph{exactly}. Consequently, the level sets of $\widetilde{D}$ form a partition of $A$ that is permuted by every short return $g$ (since $\pi_g$ is a bijection on $\{1, \dots, L\}$, distinct rounded vectors map to distinct rounded vectors). Finally, this partition has at least two blocks: by~\eqref{eq:M3} and the outside estimate for $U_1$, the first coordinate $d_{V_1}(z)$ is strictly below $p - 2\epsilon$ on a positive fraction of $U_1$ and at least $p - \epsilon$ on almost all of $A \setminus U_1$. This contradicts Lemma~\ref{lem:no-partition} and proves~\eqref{eq:M2}.
\end{proof}

\begin{corollary}[Internal maximum-degree lower bound]\label{cor:induced-deg}
At a positive continuity point $t$ of $f$ with $f = f(t) > 0$, if $U = U_n \subseteq A$ satisfies $|U|/n \to b > 0$, then
\[
  \liminf_{n\to\infty}\frac{\Delta(H_t[U])}{n} \ge P_m(b, f),
\]
where $P_m(0, f) = 0$ and for $b > 0$,
\begin{equation}\label{eq:M4}
  P_m(b, f) = \max_{0 \le p \le \min(b, f)} \frac{p(2b + f - m - p)}{b}
  = \begin{cases}
    0, & b \le (m - f)/2,\\[2pt]
    \dfrac{\bigl(b - (m - f)/2\bigr)^2}{b}, & (m - f)/2 \le b \le (m + f)/2,\\[8pt]
    \dfrac{f(2b - m)}{b}, & b \ge (m + f)/2.
  \end{cases}
\end{equation}
\end{corollary}

\begin{proof}
Since $\Delta(H_t[U]) \ge e(U, U)/|U|$, apply Theorem~\ref{thm:mixing} with $V = U$ and maximize the quadratic $p(2b + f - m - p)$ over $p \in [0, \min(b, f)]$. Its unconstrained maximizer is $p_* = b - (m-f)/2$, which lies in $[0, f]$ precisely when $(m-f)/2 \le b \le (m+f)/2$ (and automatically satisfies $p_* \le b$ since $f \le m$).
\end{proof}

\section{Simultaneous mergers and rank drops}\label{sec:tuple}

For fixed $j\ge1$ let $\mathcal M_j(t)$ consist of the ordered
$j$-tuples of distinct points of $A$ merged by a single word of
length at most $\lfloor tn^2\rfloor$. Different tuples may use different
words. Extract monotone limits of $|\mathcal M_j(t)|/n^j$ and of
the maximum number with a prescribed first entry divided by $n^{j-1}$,
simultaneously for all $j$. Call $t>0$ regular if it is a continuity
point of all these limits and of $d,f$. Only countably many times
are excluded. Define
\[
 \kappa_j=\inf\{t>0:t\text{ regular},\
                 \lim |\mathcal M_j(t)|/n^j>0\},\qquad
 \kappa=\kappa_2,\quad k=c^2/2,\quad
 D_*=\sup_{j\ge1}(\kappa_{j+1}-\kappa_j).
\]
We have $\kappa_1=0$ and $0\le\kappa_{j+1}-\kappa_j\le1/2$.
Indeed project a merged tuple onto its first $j$ entries for the lower
bound. For the upper bound merge the image of any additional entry
with the common image in at most $\binom n2$ further letters.
At regular times $f(t)=0$ for $t<\kappa$ and $f(t)>0$ for $t>\kappa$.

\begin{lemma}\label{lem:tuple}
If $|S|/n\to s>0$ and $js>m$, then
$\limsup \tau(S)/n^2\le\kappa_j$.
\end{lemma}
\begin{proof}
At regular $t$ the first-entry counts differ by $o(n^{j-1})$
uniformly. Route each point by a short return to a maximizing first
entry at the budget reduced by $n+|v|$. All but $o(n^{j-1})$
tuples there lift, since the return misses $o(n)$ points.
The reduced and original maxima agree to this precision by continuity.
Now fix regular $t>\kappa_j$. Apply $v$ to $S$. If its size is
preserved, the expected number of entries in $Sv$ of a uniform
tuple in $\mathcal M_j(t)$ is $js/m+o(1)>1$ by symmetry of the
positions. A merger of some tuple therefore compresses $Sv$.
Let $t$ decrease to $\kappa_j$.
\end{proof}

\subsection{From pairs to a time bound}

For $0\le h\le m$ put
\[
 J_c(h)=\min\left\{\frac{c+h-c(m-h-c)_+}{2},
                  \frac{(c+\min\{m,q(m,h)\})^2}{2}\right\},
 \qquad G_c(s)=J_c((m-2s)_+),
\]
where $q$ is given by~\eqref{eq:S2} and $x_+=\max(x,0)$.
The function $J_c$ is nondecreasing, with $J_c(0)=k$ and
$J_c(m)=1/2$.

\begin{lemma}\label{lem:time}
At regular $u$ with $f(u)<m$ we have $u\le J_c(f(u))$. In particular
$\kappa\le k$. For $|S|/n\to s>0$,
\begin{equation}\label{eq:profile}
 \limsup \tau(S)/n^2\le G_c(s),\qquad
 G_c(s)\le 1/2-s-c(s-c/2)_+\quad(0<s\le m/2).
\end{equation}
\end{lemma}
\begin{proof}
Write $h=f(u)<m$, $t=\lfloor un^2\rfloor$, $L=\lceil n^{5/4}\rceil$.
Some pair in $A$ takes more than $t$ letters to merge. Along a
shortest merger the pair with $i$ letters left has merge time exactly
$i$, since a shorter continuation would shorten the merger. The last
$t$ pairs are distinct edges of $E_t$ in images of $A$.

For $|w|\le L$ every neighbourhood in $E_{t+L}[Aw]$ lifts to one in
$E_{t+2L}[A]$ by choosing one preimage per vertex. Thus~\eqref{eq:S3}
holds with $b_0=m$ by regularity and stability. Theorem~\ref{thm:closure}
gives the second bound in $J_c$ when $q(m,h)<m$, and the pair
count gives it otherwise. For the first bound use the degree count
of Gu~\cite{gu2026}. Every point outside $A$ lies in some $Aw$ with
$|w|<n$, so has at least $(m-h-o(1))n$ neighbours in $G_t$, including
at least $((m-h-c)_+-o(1))n$ in $A$. Points in $A$ have at least
$(m-h-o(1))n$ neighbours there. Counting the internal degrees in $A$,
all degrees outside and the cross edges once more gives
\[
  2|E(G_t)|/n^2\ge m-h+c(m-h-c)_+-o(1).
\]
Subtract from the total pair count. This proves the time bound and,
by taking regular times below $\kappa$, gives $\kappa\le k$.

Pass to a subsequence attaining a positive limiting compression time
and take any positive regular $u$ strictly below it. Then $Sv$ has
size $|S|$ and is independent in $H_u$. If $f(u)>0$, applying
Theorem~\ref{thm:mixing} to $Sv,Sv$ and letting $p\downarrow0$
gives $2s+f(u)\le m$. Thus in all cases $f(u)\le(m-2s)_+<m$.
Let $u$ increase to the limiting time and use the first term in $J_c$.
\end{proof}

\subsection{A prescribed point and the kernel partition}

Let $\mathcal P$ be the partition of $A$ into the nonempty fibres of
$V$ restricted to $A$. Since $|vV|=o(n^3)$ and $AV\subseteq QV$,
it has $(\alpha+o(1))n$ cells. Every image $Y=Qz\subseteq A$
with $|z|=o(n^3)$ satisfies
\begin{equation}\label{eq:hit}
 \#\{P\in\mathcal P:P\cap Y=\varnothing\}=|AV|-|YV|=o(n).
\end{equation}
This follows by applying the definition of $\alpha$ to $zV$.
The error is uniform within any specified subcubic budget, by
considering a worst choice of $z$.

\begin{proposition}\label{prop:prune}
Let $Y=Qz\subseteq A$, $|z|/n^2\to\ell$, $|Y|/n\to b$.
For regular $h>0$ with $\ell+h<\kappa_{j+1}-\kappa_j$ and any
fixed $\epsilon>0$, one can prepend at most $(\kappa_j+\epsilon)n^2$
letters to $z$ to retain any prescribed $y\in Y$ and only $o(n)$
of its $H_h$-neighbours, uniformly in $y$. Consequently,
\begin{align}
 \alpha>m/2 &\ \Longrightarrow\ D_*=\kappa,\label{eq:highgap}\\
 \alpha\le m/2,\quad b<2\alpha &\ \Longrightarrow\
                     D_*\le\ell+G_c(\alpha).\label{eq:lowgap}
\end{align}
\end{proposition}
\begin{proof}
Choose regular $\lambda,t$ with $\kappa_j<\lambda<\kappa_j+\epsilon$
and $\lambda+\ell+h<t<\kappa_{j+1}$. Among the $\Omega(n^j)$ tuples
in $\mathcal M_j(\lambda)$ one has only $o(n)$ extensions in
$\mathcal M_{j+1}(t)$, since the latter set has size $o(n^{j+1})$.
Merge this tuple by $u$ to a point $p$ and choose $r$ of length
less than $n$ with $prz=y$. The image $Qvurz\subseteq Y$ retains $y$.
Each retained neighbour lifts through $urz$ to a distinct extra
entry in $A$. Following $urz$ by its merger with $y$ witnesses an
extension within the budget $tn^2$. This proves the first claim.

If $\ell+h<D_*$ choose $j$ with a gap exceeding $\ell+h$.
Let $C_Y$ consist of the unique points in cells hit just once by $Y$.
By~\eqref{eq:hit}, $|C_Y|\ge(2\alpha-b-o(1))n$ and every resulting
subimage misses only $o(n)$ points of $C_Y$. Hence
$\max_{y\in Y}|N_{H_h}(y)\cap C_Y|=o(n)$. When $b<2\alpha$
and $f(h)>0$, apply Theorem~\ref{thm:mixing} to $C_Y,Y$ along a
subsequence with convergent sizes and let $p\downarrow0$. This gives
$2\alpha+f(h)\le m$. For $\alpha>m/2$ use $Y=A$, $z=v$ to deduce
$f(h)=0$ for every regular $h<D_*$. Since $D_*\ge\kappa$,
\eqref{eq:highgap} follows. Otherwise $f(h)\le m-2\alpha$ even
when $f(h)=0$. Apply Lemma~\ref{lem:time} as $h\uparrow D_*-\ell$
if $D_*>\ell$ to obtain~\eqref{eq:lowgap}.
\end{proof}

\section{Linear length and large ranks}\label{sec:large}

Extract the limiting minimum rank densities $b_i$ within $in$ letters
for positive integers $i$ and put $b_*=\inf_i b_i$. Thus
$\alpha\le m\le b_*\le1$. We shall need two bounds on these quantities.
\begin{equation}\label{eq:linear}
 2\alpha\le b_* \quad\text{if some regular $t$ has }0<f(t)<m,
 \qquad
 \kappa\le
 \begin{cases}
  (1-b_*)^2/2 & b_*<2m,\\
  1/2-m & b_*\ge2m .
 \end{cases}
\end{equation}
If $2\alpha>b_*$, an image obtained in $O(n)$ letters meets
one of the disjoint sets in Lemma~\ref{lem:mass} in exactly one point. We show
that this forces $f$ to take only the values $0$ and $m$ at
regular times.

\subsection{Disjoint targets}

For a row $x\ge0$ of total mass $n$, write $xw$ for its pushforward
by $w$ and $x(F)$ for its mass on $F$.

\begin{lemma}\label{lem:mass}
For each $0<\epsilon<\alpha$ there is $\tau>0$ such that for all
large $n$ there are at least $(\alpha-\epsilon)n$ disjoint nonempty
proper sets $F\subset Q$ with the following property. For each such
$F$ the distinct sets $w^{-1}F=\{q:qw\in F\}$, $|w|\le\lfloor\tau n^2\rfloor$,
are nonempty and form an antichain under inclusion.
\end{lemma}

\begin{proof}
Choose a fixed integer $M$ large enough that all words
of length at most $n^3/M$ have rank at least
$(\alpha-\epsilon/3)n$ eventually. With $\lambda=M/n^2$ and
$\psi(t)=t/(1+t)$ maximize
\[
 \min_u\left\{\sum_q\psi((xu)_q)+\lambda |u|\right\}
 \qquad (x\ge0,\ |x|=n).
\]
The empty word gives a cutoff of $n^3/M$, so a maximum exists.
Call the minimizing words active. There is a law on them for which
the expected gradient $g$ satisfies $(y-x)g\le0$ for every
nonnegative row $y$ of mass $n$. Indeed, in the finite game with
entries $(n e_i-x)g_u$ for the gradients $g_u$ with respect to $x$ and unit
rows $e_i$, a strictly positive row guarantee would give a feasible
direction increasing all active values, contradicting maximality.
The minimax theorem gives the desired law.

For a fibre $F$ of an active word put $m_F=x(F)$ and $t_F=xw(F)$.
Compare $wu$ with $u$ by minimality of $u$ and take $y=xw$ in the gradient
inequality. The identity
\[
 \psi(m)+\psi'(m)(t-m)-\psi(t)
       =\frac{(t-m)^2}{(1+m)^2(1+t)}
\]
then gives
\[
  \mathbb E_u\sum_F\frac{(t_F-m_F)^2}{(1+m_F)^2(1+t_F)}
                  \le\lambda |w| .
\]
For $H=\lfloor\tau n^2\rfloor$, $0<\tau\le1$, and $1\le|w|\le H$ put $s_w=(xw-x)/\sqrt{|w|}$.
There is a probability law on these rows for which
$\max_w |s_w b|^2\le n\,\mathbb E_w |s_w b|^2$ for every column $b$.
Indeed maximize the determinant of $\mathbb E_w s_w^{\mathsf T}s_w$
on their span. In positive dimension a basis gives positive determinant.
Differentiating its logarithm towards each point mass bounds the squared
norm in the inverse matrix by the dimension, so Cauchy--Schwarz applies.
In dimension zero every $s_w$ vanishes.

Choose $K\ge6/\epsilon$. At most $\epsilon n/3$ fibres of each
active word have cardinality or mass exceeding $K$.
For each remaining fibre put $D_F=\max_w |s_w \one_F|$ on this
window, so $t_F\le K+\sqrt H D_F$. Divide the tangent estimate by
$|w|$ and average with the design law independently of the active
word. For $0<\tau\le1$ this gives
\[
 \mathbb E_u\sum_{|F|,m_F\le K}
     \frac{D_F^2}{(1+K)^2(1+K+nD_F)}
              \le n\lambda=M/n .
\]
Choose $L$ with $M(1+K)^2(1+K+L)/L^2<\epsilon/3$ and take
$\tau$ small enough that $L\sqrt\tau<1/8$. By monotonicity of the
summand, some active word has at most $\epsilon n/3$ additional
failures of the bound $D_F\le L/n$. For each remaining fibre, $|xw(F)-x(F)|\le L\sqrt{|w|}/n$ throughout the window. These fibres form $\mathcal F$. They are proper for large $n$. Routing an atom of mass
at least one into each such $F$ in at most $n-1$ letters gives
$m_F\ge1/2$ for large $n$.

For $|w|\le B=\lfloor\tau n^2\rfloor-n$, each retained $F$ has
$xw(F)\ge m_F-1/8>0$. If $u^{-1}F\subsetneq w^{-1}F$ within this
budget, route an atom of mass at least one into their difference
by a word $t$ of length less than $n$. Then
$1\le xtw(F)-xtu(F)\le 2L\sqrt\tau<1/4$.
Replacing $\tau$ by $\tau/2$ absorbs the $n$ letters reserved for
routing.
\end{proof}

\subsection{A selector forces a jump in the pair profile}

Call a word $s$ a selector for $F$ if $Qs\cap F=\{p\}$.
Assume $F$ satisfies the preceding antichain and nonemptiness
conditions through $B=\lfloor\tau n^2\rfloor$ and $|s|=O(n)$.
Put $P=s^{-1}F$. This is the fibre of $s$ over $p$, and is proper
since otherwise $P$ would strictly contain $F$.
For $X=Qz$ let
\[
 \mathcal H(X)=\{X\cap w^{-1}P: |w|\le n\},\qquad
 h_0=n+|s|,\quad J(z)=\left\lfloor\frac{B-|z|-h_0}{h_0}\right\rfloor .
\]
Let $G[X]$ join two points belonging to a common member of
$\mathcal H(X)$. This is the restriction of a single graph on $Q$.
Every edge merges within $h_0$ letters by applying $ws$.

\begin{lemma}\label{lem:component}
If $J(z)\ge0$ and $W\subseteq X$ has $|W|\le J(z)$, then
$G[X\setminus W]$ has a component with at least $2+2(J(z)-|W|)$ points.
\end{lemma}
\begin{proof}
The equations $y(U)=1$ for $U\in\mathcal H(X)$ have no real row
solution on $X$. Indeed extend such a row by zero to $Q$.
For transition matrices $M_w$, the spans of $(M_w-I)\one_P$ over
$|w|\le i$ start at dimension zero and stabilize by $i=n$.
Equality at consecutive indices implies invariance under all letters
by expanding $M_{aw}-I=M_a(M_w-I)+(M_a-I)$. The row would therefore
give count one at every length, whereas a reset word followed by
a route outside $P$ gives zero.

Linear duality gives a relation
$\sum_{i=1}^r a_i\one_{U_i}=0$ with $\sum_i a_i\ne0$ on distinct
columns of this family. In a shortest such relation all coefficients
are nonzero, the columns have rank $r-1$, and their intersection graph
is connected. Indeed a second independent relation gives a nonzero
one of sum zero by subtraction, allowing cancellation of one
coefficient. Disconnected components would split the relation.
Each point of the union occurs at least twice.

If $J(z)\ge1$, one prefix can isolate any chosen $q\in X$.
Route $p$ by a word $r'$ of length less than $n$ to a preimage of
$q$ under $z$ and replace $X$ by $Y=Qsr'z\subseteq X$.
If $q\in X\cap w^{-1}P$ then
$P\subseteq(sr'zws)^{-1}F$. The antichain forces equality,
so this column meets $Y$ only at $q$. All columns remain nonempty
by the word budget. The new value of $J$ drops by at most one.

Any relation of nonzero sum as above must have at least $3+2J(z)$
terms. Choose $q$ in its union and restrict to $Y$. All terms
containing $q$ now cancel, since their coefficients sum to zero.
At least two disappear. Combine equal columns and discard zero
coefficients. Repeat $J(z)$ times. At least three distinct nonempty
columns are needed at the end.

Finally isolate each point of $W$ still present, skipping points
already lost. In the nested final image the surviving points of $W$
are isolated. A shortest relation there has rank at least
$2+2(J(z)-|W|)$ and its union lies in one component of at least
that size. This component avoids $W$.
\end{proof}

\begin{lemma}\label{lem:jump}
Under the selector hypothesis every regular time satisfies
$f(t)\in\{0,m\}$.
\end{lemma}
\begin{proof}
Start at $A=Qv$, so $J(v)\ge\gamma n$ for some fixed $\gamma>0$.
Write $G=G[A]$ in this proof.
Suppose that $0<f(t)<m$ at a regular time. Write $H=H_t$ and
define the normalized row distance
\[
      d_H(x,y)=n^{-1}\sum_{a\in A}|H(x,a)-H(y,a)|.
\]
By \eqref{eq:M1} and the $o(n)$ missing points of a short return $g=uv$,
$|u|\le n-1$, we have $d_H(xg,yg)=d_H(x,y)+o(1)$ uniformly in
$x,y,g$. Also
\begin{equation}
             \max_{xy\in G}d_H(x,y)=o(1).                           \label{eq:rowclose}
\end{equation}
Append $v$ to a word of length at most $h_0$ merging the pair.
This is a return missing $o(n)$ points of $A$. The two final rows agree, so \eqref{eq:M1} gives the estimate.

For every $\epsilon>0$ there exists $\eta>0$ such
that every ball of radius $\eta$ in $d_H$ contains at most
$\epsilon n$ points for all large $n$. To see this, suppose along a subsequence
there are balls of radius $o(1)$ containing at least $\epsilon n$
points. Sending their centres to arbitrary points by short returns
gives a common radius $\xi_n=o(1)$ with every ball of that radius
containing at least $\epsilon n/2$ points. Choose a maximal set of
centres mutually more than $2\xi_n$ apart. Their $\xi_n$-balls are
disjoint, so there are boundedly many centres, and their
$2\xi_n$-balls cover $A$. Pass to limits of the number of centres
and all their pairwise distances. Assign each point to a covering
centre, and group centres at limiting distance zero. The resulting
classes have diameter $o(1)$ and different classes have distances
bounded below by a fixed positive constant. Every short return
permutes the classes exactly for large $n$ by uniform preservation
of distance. There are at least two classes since
\[
  \frac1{|A|^2}\sum_{x,y\in A}d_H(x,y)
       \longrightarrow 2 f(t)(m-f(t))/m>0
\]
by uniform degrees. This contradicts Lemma~\ref{lem:no-partition}.

We first reduce the maximum degree of $G$ so that \eqref{eq:rowclose} controls the number of edges cut by a partition. Choose an integer $D>4/\gamma$.
As long as some vertex in the current induced graph has more than
$D$ neighbours, use the prefix construction above to keep it and
remove those neighbours. This takes fewer than $\gamma n/4$ steps
because the images are nested. Write $Y$ for the resulting image.
Its graph is $G[Y]$, since restricting the sets of
$\mathcal H(A)$ to $Y$ restricts exactly their pairs.
The component bound applies afresh with a remaining budget of at least
$3\gamma n/4$ steps and maximum degree at most $D$.

Sample $N$ independent uniform points of $A$ and colour $Y$ by the
$N$ adjacency entries in $H$ at those points. The expected number
of ordered pairs of equal colour is at most
\[
            (\epsilon+\exp(-N\eta))n^2.
\]
Indeed for each first vertex at most $\epsilon n$ choices lie in
its $\eta$-ball. Each other pair is separated in one trial with
probability at least $\eta$, since $|A|\le n$. Choose
$\epsilon<\gamma^2/64$ and then a fixed $N$ with
$\exp(-N\eta)<\gamma^2/64$. With probability at least $1/2$ every
class has fewer than $\gamma n/2$ points, by Markov's inequality.
The expected number of edges of $G[Y]$ crossing classes is $o(n)$
by \eqref{eq:rowclose}, $|A|/n\to m>0$ and the bounded degree. Thus one can delete
$o(n)$ endpoints of crossing edges and leave every component of size
below $\gamma n/2$. This contradicts Lemma~\ref{lem:component}.

\end{proof}

\subsection{Proof of the linear-length bounds}

If $2\alpha>b_*$, choose $\epsilon>0$ and a fixed $i$ with
$b_i<2(\alpha-\epsilon)$. A minimum image within $in$ letters
meets every target in Lemma~\ref{lem:mass}. Since the targets are
disjoint, it meets one in a singleton. Lemma~\ref{lem:jump} proves
the first assertion of~\eqref{eq:linear}.

For the second, let $i=i_n\to\infty$ slowly enough that
$L=i^2 n=o(n^2)$ and the minimum densities at $in$ and $(i^2+2i)n$
both converge to $b_*$. Take $B=Qz$ minimizing at $in$.
Every word of length at most $L+|z|$ loses $o(n)$ points on $B$.
Extract its degree profile $f_B$ as for $A$.
Lemmas~\ref{lem:reg-inv} and~\ref{lem:no-partition} and
Theorem~\ref{thm:mixing} apply to $B$, using only bounded products
of short returns in the mixing proof. Such products fit this window.
The time estimate in Lemma~\ref{lem:time} applies with $m=b_*$,
$c=1-b_*$ and the present $L$, since $L/n\to\infty$.

For $0<u<\kappa$ regular for both profiles, $Az\subseteq B$ has
density $m$ and $o(n^2)$ edges at time $u$ by lifting to $A$ with
a shift of $|z|$. If $f_B(u)>0$, mixing gives $2m+f_B(u)\le b_*$,
so the first term of $J_{1-b_*}$ gives $u\le1/2-m$.
If $f_B(u)=0$, the second gives $u\le(1-b_*)^2/2$, at most $1/2-m$
when $b_*\ge2m$. Let $u\uparrow\kappa$ when $\kappa>0$.
This proves~\eqref{eq:linear}.

\section{Averaging over the kernel partition}\label{sec:kernel}

Mixing alone gives no positive lower bound in~\eqref{eq:M4} when
$2b+f\le m$. Word images have the extra constraint~\eqref{eq:hit}.
To use it, we translate a set and a word image together, keeping
their incidence count almost unchanged.

Fix a regular time $h$. Write $H=H_h$, $f=f(h)$, and for $U\subseteq A$ put
\[
          d_U(x)=\frac1n\sum_{y\in U}H(x,y).
\]
All Hilbert space norms and averages on $A$ and its powers in the
next lemma use uniform probability measures. Densities of sets
and degrees elsewhere continue to use $n$ as divisor.

\begin{lemma}\label{lem:avg} Given $U\subseteq A$ and a fixed continuous real
function $\phi$ on $[0,1]$, there are probability laws on products
$g$ of returns of total length $o(n^2)$ such that
\begin{equation}
 \left\|\mathbb E_g\phi(d_{Ug})-
           \operatorname{avg}_{x\in A}\phi(d_U(x))\right\|_2=o(1).\label{eq:avg}
\end{equation}

\end{lemma}
\begin{proof} Write $\mathcal R$ for the returns $uv$, $|u|<n$. By \eqref{eq:M1}
and the $o(n)$ lost points, for every $a\in\mathcal R$,
\[
                  d_{Ua}(xa)=d_U(x)+o(1)
\]
uniformly in $x,U,a$. This holds for products of length $o(n^2)$
in original letters by the same lifting argument. Choose
$L_n\to\infty$ with $L_n(n+|v|)=o(n^2)$. For $i=0,\ldots,L_n$,
minimize the squared norm over the convex hull of the functions
$\phi(d_{Ug})$ for products of at most $i$ returns. These minima
decrease from a bounded value. Choose $i<L_n$ where the decrease
is $o(1)$, and let $F$ attain the minimum at $i$.

Appending a fixed $a\in\mathcal R$ to each product in the average
for $F$ gives $F_a$ in the next hull with $F_a(xa)=F(x)+o(1)$
uniformly, by uniform continuity. The functions are bounded and $a$
misses $o(n)$ points, so $\|F_a\|_2^2=\|F\|_2^2+o(1)$. Apply the
next minimum to the midpoint of $F,F_a$. The parallelogram identity
gives $\|F-F_a\|_2=o(1)$ uniformly in $a$. In particular, with
$W=F-\operatorname{avg} F$,
\[
                       \|W(\cdot\, a)-W\|_2=o(1).
\]

For fixed $r\ge1$ take the averaging operator $K_r$ from functions
on $A^r$ to functions on $A$ with kernel
$\prod_{i=1}^r H(x,y_i)$. The kernel of $K_rK_r^*$ is
\[
           L_r(x,z)=
            \left(\operatorname{avg}_{y\in A}H(x,y)H(z,y)\right)^r .
\]
By \eqref{eq:M1}, $L_r(xa,za)=L_r(x,z)+o(1)$ uniformly. Replacing the average
over $z$ by one over $za$ costs $o(1)$ for bounded functions.
The preceding $L^2$ estimate now gives
\[
      (K_rK_r^*W)(xa)=(K_rK_r^*W)(x)+o(1)
\]
uniformly in $x,a$. Every $x$ can be sent to every point by a
single return. Hence the oscillation of this function is $o(1)$.
Pairing with the mean-zero $W$ gives $\|K_r^*W\|_2^2=o(1)$.

For an arbitrary fixed $\eta>0$ approximate $\phi$ uniformly within
$\eta$ by a polynomial. The constant term pairs to zero with $W$. Each positive-degree monomial $d_{Ug}^r$ is $K_r$ applied
to $(|A|/n)^r\one_{(Ug)^r}$, a function bounded by one.
Averaging and pairing with $W$ gives
$\|W\|_2^2=\langle W,F\rangle\le\eta\|W\|_2+o(1)$.
Let $\eta$ tend to zero. The average of $F$ differs from the average
of $\phi(d_U)$ by $o(1)$ by the uniform estimate for products.

\end{proof}

For $a\in[0,m]$ let $W_a(U)$ be the $\lfloor an\rfloor$ points
of $A$ of lowest $d_U$, with an arbitrary tie rule and truncation
at $|A|$. Suppose $Y=Qz\subseteq A$ with $|z|=o(n^3)$, $|Y|/n\to b$.
Choose an integer $j\ge1$ with
\[
  \frac{m}{j+1}<\alpha\le\frac mj,\qquad
  \rho=\frac{(j+1)\alpha-m}{m},\qquad w=j\rho\in(0,1].
\]

\begin{theorem}\label{thm:tail} Pass to any subsequence on which the empirical
distributions of $d_U$ on $A$ and $Y$, with mass $1/n$ per point,
converge weakly. At every common continuity level $t$ put
$x=\lim|\{p\in A:d_U(p)\le t\}|/n$. Then
\begin{equation}
 \lim\frac1n|\{p\in Y:d_U(p)>t\}|
 \ \ge\ \max\left\{b-x,\
            w(m/j-x)_++(1-w)(m/(j+1)-x)_+\right\}.\label{eq:tail}
\end{equation}
In particular for any such $Y$ and any $U\subseteq A$,
\begin{equation}
 e(U,Y)\ \ge\ w\,e(U,W_{m/j}(U))
       +(1-w)e(U,W_{m/(j+1)}(U))-o(n^2).\label{eq:inc}
\end{equation}
If $e(U,Y)=o(n^2)$, then $e(U,W_{m/j}(U))=o(n^2)$.

\end{theorem}
\begin{proof} Pass further so the number of size $r$ cells of $\mathcal P$
divided by $n$ tends to $\nu_r$ for $1\le r\le j$. Then
\[
           \sum_{r=1}^j(j+1-r)\nu_r\ge (j+1)\alpha-m .
\]
Use a continuous majorant $\phi$ of $\one_{[0,t]}$ taking
values in $[0,1]$ and zero above $t+\eta$, for $0\le t<1$.
Under \eqref{eq:avg} the expected number of size $r$ cells containing a point
with $d_{Ug}\le t$ is at most the sum of $\mathbb E_g\phi(d_{Ug})$
over their $r(\nu_r+o(1))n$ points. The $L^2$ error contributes
$o(n)$ by Cauchy--Schwarz. Each remaining cell forces a point of
$Yg$ with $d_{Ug}>t$, apart from $o(n)$ exceptions by \eqref{eq:hit}.
Lifting back to $Y$ gives distinct points with $d_U>t-o(1)$.
Use continuity at $t$ and then let $\eta\downarrow0$. The lower
bound is at least
\[
                  \sum_{r=1}^j \nu_r(1-rx/m)_+.
\]
At $t=1$ both sides vanish. For $m/(j+1)\le x\le m/j$,
$1-rx/m\ge(j+1-r)(1-jx/m)$ when $r\le j$. This gives the required
second term. For $x<m/(j+1)$ that term is $\alpha-x\le b-x$.
The ordinary bound $b-x$ holds throughout. Integrate the tails
over $0\le t\le1$ to obtain \eqref{eq:inc}, using subsequence selection
for arbitrary sequences.

\end{proof}

\begin{corollary}\label{cor:middle}
Suppose $m/3<\alpha\le m/2$. Put $\rho=(3\alpha-m)/m$ and $w=2\rho$. At each regular time $h$
write $f=f(h)$. For every subcubic word image $Y\subseteq A$,
\begin{equation}
 \liminf\frac{e(Y,Y)}{n^2}\ge\rho^2 f^2,\qquad
 \liminf\frac{\Delta(H_h[Y])}{n}\ge\frac{\rho f^2}{m}.\label{eq:degree}
\end{equation}
\end{corollary}
\begin{proof}
Put $W=W_{m/2}(Y)$. Successive applications of \eqref{eq:inc} give
$e(Y,Y)\ge 2\rho e(W,Y)-o(n^2)$ and
$e(W,Y)\ge 2\rho e(W,W_{m/2}(W))-o(n^2)$. For $f=0$ both lower bounds are zero. For $f>0$ the last two half-sized
sets have at least $(f^2/4-o(1))n^2$ ordered incidences by \eqref{eq:M2}
with $p=f/2$. Also if the normalized maximum degree on $Y$ tends
to $D$, then all but $o(n)$ points of $W$ have $d_Y\le D+\epsilon$
for any fixed $\epsilon>0$. At a common continuity level in $(D,D+\epsilon)$ the tail
on $Y$ vanishes, so~\eqref{eq:tail} forces $x\ge m/2$. Thus $e(W,Y)/n^2\le mD/2+o(1)$, proving
the second assertion along a minimizing subsequence.
\end{proof}

\section{Rank loss and the third merger threshold}\label{sec:reduce}

Write $\delta=1/9000$, so that $1/9-\delta=111/1000$.
Suppose that the limsup in Theorem~\ref{thm:main} is at least
$1/9-\delta$. By Lemma~\ref{lem:scc} choose a strongly connected
sequence attaining the limsup and extract the profiles above.
Then $0<\alpha\le m$.
Some regular time has $0<f(t)<m$. Otherwise every regular $t>k$
has $f(t)=m$ by Lemma~\ref{lem:time}. In that case applying $v$
to any set of positive limiting density either compresses it or
leaves a set containing an edge of $H_t$, as the complement has
maximum degree $o(n)$. Integration gives a ratio at most
$mk=mc^2/2\le2/27$, a contradiction. Thus both parts
of~\eqref{eq:linear} hold.

Integrate over $(0,\alpha)$ by Lemma~\ref{lem:gap-int} with $QV$.
At density $s$ we may use $G_c(s)$ and every $\kappa_j$ with
$js>m$ by Lemmas~\ref{lem:time} and~\ref{lem:tuple}. Endpoints
have measure zero.

\subsection{Bounds on the initial rank and defect}

For ranks up to $m/3$ the linear bound in~\eqref{eq:profile} gives
\begin{equation}
                    \int_0^{m/3}(1/2-s)\,ds
                        =\frac19-\frac{c(1+c)}{18}.\label{eq:base}
\end{equation}

Suppose $\alpha>m/2$.
If $c<0.01$, then $\kappa_4\le3\kappa\le3k$ by~\eqref{eq:highgap}.
Using $1/2-s$ up to $m/4$ and $\kappa_4$ above it gives at most
$m/8-m^2/32+3k<0.094$. Assume $c\ge0.01$.
If $b_*\ge2m$, the integral up to $m/2$
and the part above it sum to at most
\[
                  \frac{1-c^2}{8}+\frac m2(1/2-m)
                       =\frac m2-\frac{5m^2}8\le1/10
\]
by \eqref{eq:linear}. Otherwise the contribution above $m/2$ is at most
\[
      (\alpha-m/2)\kappa\le
           (b_*-m)(1-b_*)^2/4\le c^3/27 ,
\]
by \eqref{eq:linear} and maximization on $m\le b_*\le1$.
On $(m/3,m/2)$ use $\kappa_3\le2\kappa\le c^2$ from \eqref{eq:highgap}.
Adding to \eqref{eq:base} gives at most
\[
                 \frac19+\frac{c(-3+6c-7c^2)}{54}\le \frac19-\frac{2c}{63}<\frac{111}{1000},
\]
since $3-6c+7c^2\ge12/7$. Thus $\alpha\le m/2$.

Integrating $1/2-s$ to $\alpha$ now gives
$\alpha(1-\alpha)/2\ge111/1000$, whence $\alpha>0.332$.
Every word of length $O(n^2)$ has lower limiting rank density at
least $\alpha$, so at every continuity point of $d$ we have
\begin{equation}\label{eq:ceiling}
                   d(t)\le1-\alpha<0.668.
\end{equation}
Integrating the stronger bound in~\eqref{eq:profile} to $m/2$ gives
$(1-c^2-c(1-2c)_+^2)/8$. For $1/5<c\le1/2$ the quantity
$c^2+c(1-2c)^2=c-3c^2+4c^3$ is strictly greater than its value
$14/125$ at $1/5$, since its derivative is $12(c-1/4)^2+1/4$.
For $c\ge1/2$ already $c^2\ge1/4$. Both ranges give a coefficient strictly below $111/1000$.
At $c=1/5$ the integral equals $111/1000$, so we retain this
endpoint. We have proved
\[
                  0\le c\le1/5,\qquad 0.332<\alpha\le m/2.
\]

\subsection{Repeated removal of neighbours}
Put
\[
 a=\alpha/m,\qquad \rho=(3a-1)_+,\qquad
 L=\kappa_3,\qquad g=1/2-\alpha-c(\alpha-c/2).
\]
Since $\alpha>c/2$, \eqref{eq:profile} gives $G_c(\alpha)\le g<0.168$.
For every fixed $j\ge1$,
\begin{equation}
                   \kappa_{j+1}\le 2\kappa_j+g.\label{eq:rec}
\end{equation}
If $\kappa_{j+1}-\kappa_j\le g$ this follows from $\kappa_j\ge0$.
Otherwise take a regular $h$ between $g$ and the gap.
By Lemma~\ref{lem:time}, $f(h)>m-2\alpha$. Using Proposition~\ref{prop:prune} once on $A$
leaves density at most $m-f(h)<2\alpha$ at cost at most
$(\kappa_j+\epsilon)n^2+o(n^2)$. Pass to limiting length and size
and apply \eqref{eq:lowgap}. Thus $\kappa_{j+1}-\kappa_j\le D_*\le\kappa_j+\epsilon+g$
for every $\epsilon>0$, proving~\eqref{eq:rec}. In particular
$L\le2k+g<0.208<1/4$ and $\kappa_4\le2L+g$.

For $i\ge1$ define
\[
    F_i=2(L-(i+2)k)_+,\qquad
    B_0=1,\qquad B_i=B_{i-1}-P_1(B_{i-1},F_i).
\]
For every fixed $i\ge0$ we have
\begin{equation}
 \begin{aligned}
    B_i&\ge a,\\
    4\rho(L-(i+3)k)_+^3&\le 3k(B_i-a),\\
    B_i<2a&\quad\Longrightarrow\quad \kappa_4\le L+ik+g .
 \end{aligned}\label{eq:iter}
\end{equation}

Start at $Y_0=A$ and, at step
$j$ with $F_j>0$, take a regular $h_j$ just below $L-jk$.
On $Y_{j-1}$ select a point of maximum internal degree at $h_j$.
Prepend the word of Proposition~\ref{prop:prune} for the gap $\kappa_3-\kappa_2$
to keep that point and remove all but $o(n)$ of its neighbours.
The old word has length at most $((j-1)(k+\epsilon)+o(1))n^2$.
For $(j-1)\epsilon<L-jk-h_j$ the limiting cost of the old word
plus $h_j$ is less than $L-k\le\kappa_3-\kappa_2$.
For a fixed number of steps, first take limits of the image sizes
and lengths on a subsequence, then let $h_j\uparrow L-jk$ and
$\epsilon\downarrow0$, taking joint subsequential limits again.
When $F_j=0$ leave the image unchanged.

Write $y_j$ for the resulting density divided by $m$, so $y_0=1$.
Lemma~\ref{lem:time} gives a lower bound $F_j$ for the limiting
$f(h_j)/m$ at positive steps. For $f(h_j)=m$ we have $f(h_j)/m=1>F_j$.
Otherwise $2h_j\le 2c^2+(1+c)f(h_j)$ gives the lower bound
$2(L-jk-c^2)/(1-c^2)\ge F_j$ in the limit. Since $P_m(mb,mF)=mP_1(b,F)$, Corollary~\ref{cor:induced-deg}
bounds the loss at each step. When $\rho>0$ we also have
Corollary~\ref{cor:middle}. Together these give
\[
     a\le y_j\le y_{j-1}
                 -\max\{P_1(y_{j-1},F_j),\rho F_j^2\}.
\]
The map $b\mapsto b-P_1(b,F)$ is nondecreasing.
On the three intervals in~\eqref{eq:M4} its derivatives are $1$, $(1-F)^2/(4b^2)$ and $1-F/b^2$, all nonnegative since $b\ge(1+F)/2$ on the last piece. The maximum formula shows that $b-P_1(b,F)$ is nonincreasing in $F$. Thus $y_i\le B_i$.
If $B_i<2a$, apply \eqref{eq:lowgap} to the actual images in the construction
before sending the slacks to zero. This gives $D_*\le ik+g$ and hence $\kappa_4\le L+ik+g$.
For the second assertion of~\eqref{eq:iter}, sum the losses $\rho F_j^2$ over the next
$N$ steps. If $k=0$, then $B_i-a\ge4N\rho L^2$ for every fixed $N$.
Thus $\rho L^2=0$, which gives the required inequality. If $k>0$,
there are only finitely many positive $F_j$. Comparison with an
integral gives
\[
 B_i-a\ \ge\ \rho\sum_{j>i} F_j^2
       \ \ge\ 4\rho\int_{i+1}^\infty(L-(x+2)k)_+^2\,dx
       =\frac{4\rho}{3k}(L-(i+3)k)_+^3 .
\]
For every fixed $i$ and
$\epsilon>0$, we obtain, along a subsequence, words of
length at most $(ik+\epsilon)n^2$ and rank at most
$(mB_i+\epsilon)n$.

\subsection{The saving below a third of the stable rank}

On $[0,m/3]$, the linear correction $c(s-c/2)_+$ to \eqref{eq:base}
gives a total saving relative to $1/9$ of
\[
                A(c)=\frac{c(1+c)}{18}
                       +\frac c2(1/3-5c/6)^2.
\]
Write $y=s/m$. On $m/4\le s\le m/2$ the linear bound equals
$1/2+c^2/2-(1-c^2)y\ge1/2-y$. Hence on $(m/4,m/3)$ the cap
$\kappa_4\le H$ saves at least the additional amount
\[
      S(c,H)=\frac{1-c}{2}
              \left((1/4-H)_+^2-(1/6-H)_+^2\right).
\]
The contribution above $m/3$ vanishes if $\alpha\le m/3$.
Otherwise integrate the constant $L$ and the linear bound separately
on $(m/3,\alpha)$. In both cases the contribution is at most
\[
     E(c,\rho,L)=\frac{(1-c)\rho}{3}
              \min\left\{L,\frac{1+5c^2-(1-c^2)\rho}{6}\right\}.
\]
Ranks above $\alpha$ have zero cost in this integral, so the estimates
up to $m/3$ apply even when $\alpha<m/3$. Our assumption therefore
requires
\begin{equation}\label{eq:needed}
                 A(c)+S(c,H)\le E(c,\rho,L)+\delta
                 \qquad\text{whenever }\kappa_4\le H.
\end{equation}

\subsection{An exact calculation on a compact interval}

Suppose $0.0015\le c\le1/5$. Then $A(c)>\delta$. Indeed $A(c)\ge0.108c$ for $c\le0.01$
by the displayed formula for $A$, and $A(c)\ge c/18$ for $c\ge0.01$.
By~\eqref{eq:needed}, $\rho>0$. Consequently
\[
       a=(1+\rho)/3,\qquad g=c^2+(1-c^2)(1-2a)/2 .
\]
We exclude the box
$[0.0015,1/5]\times[0,1/2]\times[0,1/4]$ in the coordinates
$(c,\rho,L)$ by successive bisection. Here are the bounds used on
a subbox $[c_-,c_+]\times[\rho_-,\rho_+]\times[L_-,L_+]$.
Put
\[
 k_+=c_+^2/2,\quad a_-=(1+\rho_-)/3,\qquad
 g_+=c_+^2+(1-c_-^2)(1-2a_-)/2 .
\]
Discard the box if $L_->2k_++g_+$, by~\eqref{eq:rec}.
Otherwise start with $B=1$ and $H=2L_++g_+$. For $i=0,\dots,8$
let $z=(L_--(i+3)k_+)_+$ and proceed as follows.
\begin{enumerate}
\item Discard the box if $B<a_-+4\rho_-z^3/(3k_+)$.
If $B<2a_-$ replace $H$ by $\min\{H,L_++ik_++g_+\}$.
These tests follow from~\eqref{eq:iter}, since $B\ge B_i$.
\item Discard the box if
\begin{align*}
 &\frac{c_-(1+c_-)}{18}+\frac{c_-}{2}(1/3-5c_+/6)^2+S(c_+,H)\\
 &\hspace{24mm}>
 \delta+\frac{(1-c_-)\rho_+}{3}
     \min\left\{L_+,\frac{1+5c_+^2-(1-c_+^2)\rho_+}{6}\right\}.
\end{align*}
The left side bounds $A+S$ from below, since $S$ decreases with
both arguments. The right side bounds $\delta+E$ from above,
since $\rho(1+5c^2-(1-c^2)\rho)$ increases up to $\rho=1/2$.
Thus this test contradicts~\eqref{eq:needed}.
\item If $z=0$ or $i=8$, stop the tests. Otherwise replace $B$ by
$B-P_1(B,2z)$. Since $2z\le F_{i+1}$, the monotonicity proved
above gives $B\ge B_{i+1}$ after the update.
\end{enumerate}
Bisect any remaining box in the coordinate of largest width after
multiplying the widths by $3,1,4$, respectively, taking the first
in a tie. The calculation terminates with $2239$ boxes. The
third merger bound excludes $164$, the rank loss excludes $806$,
and the integral excludes $1269$. All computations use rational
arithmetic. The ancillary program \nolinkurl{check_bound.py} performs this calculation and verifies the numerical comparisons below using the Python~3 standard library.

\subsection{The remaining range}

We have $0\le c<0.0015$. We show that $L>0.066$ and that the
cost above $m/3$ is less than $0.000044$. First,
\[
 g\le0.168-0.33\rho.
\]
For $\rho=0$ this follows from $\alpha>0.332$. For $\rho>0$ use
$g=(1+5c^2)/6-(1-c^2)\rho/3$.

If $L\le0.026$, take $H=2L+g\le0.22-0.33\rho$.
On $0\le H\le0.22$ the derivative of $S(c,H)/(1-c)$ with
respect to $H$ is at most $-0.03$. Hence
\[
 S(c,H)\ge (1-c)(0.03^2/2+0.03\cdot0.33\rho)
              >\delta+0.026\rho/3\ge\delta+E(c,\rho,L),
\]
contrary to~\eqref{eq:needed}.

For $L>0.026$ the first ten $F_i$ exceed $0.0518$. By monotonicity, $B_{10}$ is at most the tenth iterate
of $b\mapsto b-P_1(b,0.0518)$ starting at $1$. This gives
$B_{10}<0.664<2a$. Hence~\eqref{eq:iter} permits
$H=L+10k+g\le L+0.16802$. Equation~\eqref{eq:iter} at $i=0$ gives
$4\rho(L-3k)^3\le 3k(1-a)$. If $\rho>0$ the right side is at most
$c^2$ since $a>1/3$. As $3k/L<0.00013$, this gives
\begin{equation}\label{eq:residual}
         E(c,\rho,L)\le\frac{\rho L}{3}
                    \le \frac{0.251c^2}{3L^2},
\end{equation}
which also holds for $\rho=0$.

For $0.026<L\le0.04$ the last expression is less than $0.000279$,
whereas $S(c,H)>0.00087$. For $0.04\le L\le0.066$ it is at most
$0.108c\le A(c)$, whereas $S(c,H)>\delta$. Both cases
contradict~\eqref{eq:needed}. Thus $L>0.066$, and
\eqref{eq:residual} bounds the cost above $m/3$ by less than
$0.000044$.

The first eight $F_i$ now exceed $0.1318$. Iterating with this value
gives $B_8<0.501$. The images constructed in the proof
of~\eqref{eq:iter} have limiting rank density at most $mB_8$ as
the slacks tend to zero, at a limiting cost of at most
$8k\le0.000009$. Choose
\begin{equation}\label{eq:initial}
 0.00000901<\ell_0<0.00000902,\qquad \ell_i=2^i\ell_0\quad(0\le i\le5)
\end{equation}
so that every $\ell_i$ is a continuity point of $d$. This excludes
only countably many choices. Taking the slacks smaller than both
$\ell_0-8k$ and $0.501-mB_8$ gives $d(\ell_0)>0.499$.

\section{Doubling the word length}\label{sec:double}

Let $\omega(t)$ be the limiting clique number of
$G_{\lfloor tn^2\rfloor}$ divided by $n$, extracted at continuity
points as in Section~\ref{sec:prelim}. Here we use the whole state
set $Q$. A clique is a set which cannot be compressed within the
given time. In particular, for almost every $t>k$,
\begin{equation}\label{eq:omega}
                         \omega(t)\le(1/2-t)_+.
\end{equation}
Indeed the pair bound handles $t\ge1/2$. If $\omega(t)>0$ then
Lemma~\ref{lem:time} applied to maximum cliques gives
$t\le G_c(\omega(t))$. Since $G_c(s)=k$ for $s\ge m/2$, we have
$\omega(t)<m/2$, and~\eqref{eq:profile} gives the assertion.

\subsection{Comparing two ranks}

Fix $\ell>0$ such that $\ell,2\ell$ are continuity points of $d$.
Put
\[
  D=d(\ell),\qquad b=1-D,\qquad e=d(2\ell)-D,\qquad
  r(t)=(\omega(t)-b/2)_+.
\]
The area under $r$ measures the contribution of large cliques. We bound it in terms of the increase $e$ in defect.

\begin{lemma}\label{lem:double}
Let $0<\eta<b$, $e+\eta\le b$ and $q(b,e+\eta)<b$. Suppose
\[
      T\ge (D+q(b,e+\eta))^2/2+2\ell .
\]
For every integer $j\ge2$,
\begin{equation}\label{eq:area}
 \int_T^\infty r(t)\,dt
 \le \frac{j-1}{2}\ell(D/2-T+\ell)_+
        +\frac b2(1-\eta/b)^j(D/2-T)_+ .
\end{equation}
\end{lemma}

\begin{proof}
Let $X=Qz$ be an image of minimum rank within
$\lfloor\ell n^2\rfloor$ letters, so $|X|/n\to b$.
For almost every $t>T-\ell$,
\begin{equation}\label{eq:diff}
 2r(t+\ell)\le(j-1)\bigl(r(t)-r(t+\ell)\bigr)+b(1-\eta/b)^j.
\end{equation}
Take $t,t+\ell$ to be continuity points of $\omega$.
If $r(t+\ell)=0$ this follows from monotonicity.
Otherwise let $C$ be a maximum clique at time
$\lfloor(t+\ell)n^2\rfloor+n$, so $|C|/n\to\omega(t+\ell)>b/2$.

First we show that every point of $X$ has at least $(\eta-o(1))n$
neighbours in $E_{\lfloor tn^2\rfloor}[X]$.
Choose $T-2\ell<u<t-\ell$ and put $P=\lceil n^{5/4}\rceil$.
By continuity at $\ell$, all $Xw$ with $|w|\le P$ have size
$(b+o(1))n$ uniformly. For some such $w$ we have
\[
   \Delta(E_{\lfloor un^2\rfloor+P}[Xw])>(e+\eta)n .
\]
Otherwise along a subsequence Theorem~\ref{thm:closure} would give
at most $(T-2\ell+o(1))n^2$ distinct pairs in images of $X$
mergeable within $\lfloor un^2\rfloor$ letters. But $Cz\subseteq X$
has $|C|$ points and none of its pairs merges within that budget.
The last $\lfloor un^2\rfloor$ pairs along a shortest merger of
any one of them contradict the count.

For each $p\in X$ choose a word $v_p$ of length less than $n$ sending
$p$ to a preimage under $zw$ of a vertex of maximum degree in this
graph. The image $Xv_pzw$ misses at most $(e+o(1))n$ points of $Xw$,
since $|zv_pzw|\le2\ell n^2+n+P$ and $d$ is continuous at $2\ell$.
Lift one preimage in $X$ of each neighbour hit. The cost of the route
and the merger is at most $(\ell+u)n^2+n+2P<tn^2$ for large $n$.
This proves the degree bound.

Next, for each $p\in X$ choose a word $w_p$ of length less than $n$
routing a fixed member of $C$ to a preimage of $p$ under $z$.
The sets $Cw_pz$ are cliques in $G_{\lfloor tn^2\rfloor}[X]$
of size $|C|$, each containing the corresponding $p$. The extra
$n$ letters in the definition of $C$ allow for the route $w_p$.
Sample $j$ such cliques independently by choosing $p$ uniformly
in $X$. A given vertex can belong to a sampled clique only if
the sampled point is outside its fast neighbourhood. The expected
size of the intersection is therefore at most
$(b(1-\eta/b)^j+o(1))n$.

For $j$ cliques of size $s$ in a graph of clique number $w$, the
sum of the sizes of their union and intersection is at least
$2s-(j-1)(w-s)$ by Hajnal's argument~\cite{hajnal1965}.
Indeed, if $I$ and $U$ are the previous intersection and union,
then $(I\setminus K)\cup(K\cap U)$ is a clique for each new clique
$K$. Thus adding $K$ decreases the sum by at most $w-s$.
Here the union lies in $X$, so the intersection has size at least
\[
 \big(2\omega(t+\ell)-b-(j-1)(\omega(t)-\omega(t+\ell))-o(1)\big)n .
\]
Comparison with the expectation gives~\eqref{eq:diff}.

Since $D\ge c$, we have $T-\ell>k$. Thus~\eqref{eq:omega} gives
$r(t)\le(D/2-t)_+$ for almost every $t>T-\ell$.
If $T\ge D/2$ the integral vanishes. Otherwise integrate~\eqref{eq:diff}
from $T-\ell$ to $D/2-\ell$. The integral of the difference on the
right is at most
$\int_{T-\ell}^T r(t)\,dt\le\ell(D/2-T+\ell)$.
This proves~\eqref{eq:area}.
\end{proof}

\begin{corollary}\label{cor:cost}
Assume $b/2\le1/3\le m/2$ and $T\ge1/6$. For the step functions
$\varphi_n$ of Lemma~\ref{lem:gap-int}, starting at $QV$,
\begin{equation}\label{eq:charge}
 \limsup_{n\to\infty}\int_0^{1/3}\varphi_n(s)\,ds
 \le \frac19-\frac12(D/2-T)_+^2+\int_T^\infty r(t)\,dt .
\end{equation}
\end{corollary}
\begin{proof}
Truncate $\varphi_n$ at height $T$ on $[b/2,1/3]$.
By~\eqref{eq:profile} and reverse Fatou, the limiting upper bound
for the truncated integral is
\[
 \int_0^{1/3}(1/2-s)\,ds-
 \int_{b/2}^{1/3}(1/2-s-T)_+\,ds
 =\frac19-\frac12(D/2-T)_+^2 .
\]
To recover the excess, fix $t>T$. If $\varphi_n(s)>t$, the
minimizing image at the upper rank of that gap is a clique in
$G_{\lfloor tn^2\rfloor}$ with at least $sn$ points.
Thus the measure of such $s$ in $[b/2,1/3]$ has upper limit at
most $r(t)$ at each continuity point of $\omega$. Integrating
over $t$ gives~\eqref{eq:charge}, since all heights are bounded by
$1/2$.
\end{proof}

\subsection{Five applications}

\begin{proof}[Proof of Theorem~\ref{thm:main}]
Continue with the sequence of Section~\ref{sec:reduce} and the
times in~\eqref{eq:initial}. We prove the five implications
$d(\ell_i)\ge a_i\Longrightarrow d(\ell_{i+1})>a_{i+1}$.
The last column of the table records a lower bound on the saving, in units
of $10^{-9}$, if the corresponding implication were to fail.

\begin{center}
\begin{tabular}{@{}ccccrr@{}}
\toprule
$i$ & $a_i$ & $a_{i+1}$ & $\eta$ & $j$ & $10^9$ times the saving\\
\midrule
0 & 0.499 & 0.549 & 0.005 & 500 & 192900\\
1 & 0.549 & 0.594 & 0.005 & 500 & 192233\\
2 & 0.594 & 0.632 & 0.006 & 344 & 194330\\
3 & 0.632 & 0.662 & 0.008 & 214 & 203127\\
4 & 0.662 & 0.671 & 0.009 & 154 & 830859\\
\bottomrule
\end{tabular}
\end{center}

Suppose $D=d(\ell_i)\ge a_i$ but $d(2\ell_i)\le a_{i+1}$.
Set $\ell=\ell_i$ and use the notation of Lemma~\ref{lem:double}. Put
\begin{align*}
 \lambda&=2^i\cdot0.00000902,\qquad
 q_i=2(a_{i+1}-a_i+\eta)+(1-a_i)/8,\\
 T&=(a_i+q_i)^2/2+2\lambda,\qquad R_0=a_i/2-T,\\
 p&=(j-1)\lambda+(1-a_i)(1-\eta/(1-a_i))^j .
\end{align*}
We have $e+\eta\le a_{i+1}-D+\eta<1-D=b$.
Since $\sqrt{bh}\le2h+b/8$, \eqref{eq:S2} gives
\[
 D+q(b,e+\eta)
 \le D+2(a_{i+1}-D+\eta)+(1-D)/8
 =a_i+q_i-\tfrac98(D-a_i)\le a_i+q_i<1.
\]
Thus $q(b,e+\eta)<b$ and $T$ satisfies the hypothesis of
Lemma~\ref{lem:double}, since $\ell<\lambda$.
Each row gives $T>1/6$, $2R_0>p$ and
\[
                 \frac{R_0^2-pR_0-(j-1)\lambda^2}{2}>0.00016 .
\]
The entries in the last column are obtained by multiplying the
left side by $10^9$ and rounding down.

Write $R=D/2-T\ge R_0>0$. The function
$b(1-\eta/b)^j$ increases for $b>\eta$, and $b\le1-a_i$.
Consequently~\eqref{eq:area} gives
\[
              \int_T^\infty r(t)\,dt
              \le \tfrac12\big(pR+(j-1)\lambda^2\big).
\]
Since $b\le0.501$ and $m>0.9985$, Corollary~\ref{cor:cost} applies.
The saving below rank density $1/3$ is at least
\[
 \frac{R^2-pR-(j-1)\lambda^2}{2}
 \ge \frac{R_0^2-pR_0-(j-1)\lambda^2}{2}>0.00016 ,
\]
where the quadratic is increasing for $R\ge R_0$.
The cost above $1/3$ is bounded by the cost above $m/3$, which
is less than $0.000044$ by~\eqref{eq:residual}. Since
$0.00016-0.000044>1/9000$, this contradicts our assumption.

Starting with $d(\ell_0)>0.499$, the five implications give
$d(\ell_5)>0.671$, contrary to~\eqref{eq:ceiling}.
\end{proof}

\paragraph{Statement of AI use.}
The authors used OpenAI Codex to assist with mathematical reasoning,
the development and verification of the proofs, the implementation
of the rational calculations and the preparation of the manuscript.

\bibliographystyle{plain}
\bibliography{references}

\end{document}